\documentclass[aps,pra,reprint,nofootinbib]{revtex4-2}
\usepackage[T1]{fontenc}
\usepackage{aas_macros}
\usepackage{amsmath}
\usepackage{hyperref}
\usepackage[normalem]{ulem}

\usepackage{cleveref}
\crefname{appendix}{appendix}{appendices}
\Crefname{appendix}{Appendix}{Appendices}

\usepackage{amsfonts}
\usepackage{color}
\usepackage{physics}
\usepackage{appendix}
\usepackage{xspace}
\usepackage{graphicx}
\usepackage{tikz}
\usepackage{footmisc}
\usetikzlibrary{arrows.meta,decorations.pathmorphing,backgrounds}
\usetikzlibrary{matrix}
\usepackage{float}
\usetikzlibrary{calc,fit,positioning,decorations.pathreplacing}
\usepackage{verbatim}

\newcommand{\ie}{\textsl{i.e.\xspace}}

\newcommand{\eg}{\textsl{e.g.\xspace}}

\newcommand{\beq}{\begin{equation}}
\newcommand{\eeq}{\end{equation}}
\newcommand{\bea}{\begin{equation}\begin{aligned}}
\newcommand{\eea}{\end{aligned}\end{equation}}

\newlength{\wsingfig}
\newlength{\wdblefig}
\newlength{\wquadfig}
\newlength{\wtriplefig}
\newcommand{\paratitle}[1]{{\boldmath\textbf{#1}}}

\IfFileExists{bbm.sty}{\usepackage{bbm}}{}

\usepackage{etoolbox}
\makeatletter
\patchcmd{\section}{\bfseries}{\bfseries\boldmath}{}{}
\patchcmd{\subsection}{\bfseries}{\bfseries\boldmath}{}{}
\patchcmd{\subsubsection}{\bfseries}{\bfseries\boldmath}{}{}
\makeatother

\newcommand{\vN}{\mathrm{vN}}

\definecolor{darkred}{RGB}{139,0,0}

\newcommand{\gammax}{\gamma_x^{\text{PT}}}

\newcommand{\wblk}{3}       
\newcommand{\xotimes}{2.0}  
\newcommand{\xB}{-4.1}

\newcommand{\bloch}[2]{%
  \begin{scope}[shift={#1}]
    \draw[thick] (0,0) circle (0.8);
    \draw[thin, gray] (-0.8,0) arc (180:360:0.8 and 0.25);
    \draw[thin, gray, dashed] (-0.8,0) arc (180:0:0.8 and 0.25);
    \draw[-{Latex[length=1.6mm]}] (0,0) -- (0,1.15) node[above] {$\hat Z_{#2}$};
    \draw[-{Latex[length=1.6mm]}] (0,0) -- (1.15,0) node[right] {$\hat Y_{#2}$};
    \draw[-{Latex[length=1.6mm]}] (0,0) -- (-0.5,-0.6) node[below left] {$\hat X_{#2}$};
  \end{scope}}

\newcommand{\Try}{\mathrm{Tr}_y}
\newcommand{\Trx}{\mathrm{Tr}_x}

\definecolor{algblue}{RGB}{0,35,125}

\newcommand{\blochc}[5]{%
  \begin{scope}[shift={#1}]
    \draw[thick] (0,0) circle (0.8);
    \draw[thin, gray] (-0.8,0) arc (180:360:0.8 and 0.25);
    \draw[thin, gray, dashed] (-0.8,0) arc (180:0:0.8 and 0.25);
    \draw[-{Latex[length=1.6mm]}, very thick, #5] (0,0) -- (0,1.15)
      node[above, text=#5] {$\hat Z_{#2}$};
    \draw[-{Latex[length=1.6mm]}, very thick, #4] (0,0) -- (1.15,0)
      node[right, text=#4] {$\hat Y_{#2}$};
    \draw[-{Latex[length=1.6mm]}, very thick, #3] (0,0) -- (-0.5,-0.6)
      node[below left, text=#3] {$\hat X_{#2}$};
  \end{scope}}

\graphicspath{{./figures/}}

\begin{document}
\sloppy

\title{Algebraic approach to decoherence: why boundary terms are harmless}

\author{Jules Mas}
\email{jules.mas@phys.ens.fr}

\author{Lucas Pinol}
\email{lucas.pinol@phys.ens.fr}

\author{Vincent Vennin}
\email{vincent.vennin@phys.ens.fr}

\affiliation{Laboratoire de Physique de l'\'Ecole Normale Sup\'erieure, ENS, CNRS, Universit\'e PSL, Sorbonne Universit\'e, Universit\'e Paris Cit\'e, F-75005 Paris, France}

\begin{abstract}
Decoherence is usually described by tracing out an environment, which presupposes that the system is a tensor factor of the global Hilbert space. This assumption fails, or becomes ambiguous, in many situations, from identical particles to gauge theories. It already does for two harmonic oscillators: a boundary term in the action leaves the dynamics unchanged but redefines the canonical momenta, and thereby changes the purity obtained by partial trace. We formulate decoherence instead in terms of the algebra generated by the accessible observables. The reduced state is then a classical distribution over sectors labelled by the centre of this algebra, each carrying a quantum state, so that purity and entropy split into classical and quantum contributions. We apply this framework to coupled qubits and oscillators. Defining the system through its position and velocity yields results free of boundary-term ambiguities. For interactions non-linear in the velocity, a variable that one would naively assign to the environment now enters the algebra as a classical variable, and decoherence indicators reflect its statistical spread.
\end{abstract}

\maketitle

\tableofcontents

\section{Introduction}
\label{sec:intro}

\subsection{Decoherence by partial trace}
\label{sec:intro:standard}

Decoherence~\cite{Zeh:1970zz,Zurek:1981xq,Zurek:1982ii,Joos:1984uk} is the process by which a quantum system, through its unavoidable interaction with surrounding degrees of freedom, loses the ability to display interference effects between certain of its states (see \cite{Zurek:2003zz,Schlosshauer:2003zy,Schlosshauer:2019ewh,Breuer:2007juk} for reviews). 
Its standard formulation rests on the partial-trace program, which relies on a splitting of the total Hilbert space into a tensor product,
\begin{equation}
\label{eq:intro:TPS}
\mathcal{H} = \mathcal{H}_{\mathrm{S}} \otimes \mathcal{H}_{\mathrm{E}}\, .
\end{equation}
Here, $\mathcal{H}_{\mathrm{S}}$ describes the ``system'' one is interested in, and $\mathcal{H}_{\mathrm{E}}$ the ``environment'', \ie~all the remaining degrees of freedom, which are not observed. The global state $\hat{\rho}$ evolves unitarily, and generically becomes entangled across the partition~\eqref{eq:intro:TPS}. The state of the system alone is described by the reduced density matrix, obtained by tracing out the environment,
\begin{equation}
\label{eq:intro:partial:trace}
\hat{\rho}_{\mathrm{S}} = \mathrm{Tr}_{\mathcal{H}_\mathrm{E}} \left(\hat{\rho}\right) .
\end{equation}
The reduced state $\hat{\rho}_{\mathrm{S}}$ is the unique density matrix on $\mathcal{H}_{\mathrm{S}}$ that reproduces the expectation values of all system observables, \ie~the Hermitian operators $\hat{A}$ acting on $\mathcal{H}_{\mathrm{S}}$,
\begin{equation}
\label{eq:intro:reduced:state:property}
\text{$\langle \hat{A} \rangle = $}\mathrm{Tr}_{\mathcal{H}_\mathrm{S}}\left(\hat{\rho}_{\mathrm{S}} \hat{A}\right) = \mathrm{Tr}_{\mathcal{H}}\left[\hat{\rho} \left(\hat{A}\otimes \hat{1}_{\mathrm{E}}\right)\right] .
\end{equation}

Decoherence then manifests itself as the dynamical suppression of the off-diagonal elements of $\hat{\rho}_{\mathrm{S}}$ in the pointer basis, \ie~as the transformation of a coherent superposition into a statistical mixture, from the point of view of the system.

A convenient, basis-independent measure of this loss of coherence is the purity
\begin{equation}
\label{eq:intro:purity}
\gamma_{\mathrm{S}} = \mathrm{Tr}_{\mathcal{H}_\mathrm{S}} \left(\hat{\rho}_{\mathrm{S}}^2\right) .
\end{equation}
Indeed, since $\hat{\rho}_{\mathrm{S}}$ is a positive semi-definite operator with unit trace, it can always be diagonalised as
\begin{equation}
\label{eq:statistical:mixture}
\hat{\rho}_\mathrm{S}=\sum_{i}p_{i}\ket{\phi_{i}}\bra{\phi_{i}}\  ,
\end{equation}
by which it describes a statistical mixture of the orthogonal states $\ket{\phi_{i}}$, with respective probabilities $p_{i}$ satisfying $0\leq p_{i}\leq 1$ and $\sum_{i}p_{i}=1$. \Cref{eq:intro:purity} then gives 
\begin{equation}
\gamma_{\mathrm{S}}=\sum_{i}p_{i}^2\, .
\end{equation}
It equals one if and only if $\hat{\rho}_{\mathrm{S}}$ is a pure state ($p_i=\delta_{i,i_0}$), and it decreases as the system gets entangled with its environment, down to $1/d_{\mathrm{S}}$ for a maximally mixed state ($p_i=1/d_{\mathrm{S}}$) in a Hilbert space of finite dimension $d_{\mathrm{S}}$. 

When the global state is pure, $\gamma_{\mathrm{S}}<1$ signals entanglement between system and environment, which can be further characterised by the von-Neumann entropy
\begin{equation}
S_{\mathrm{S}} = - \mathrm{Tr}_{\mathcal{H}_\mathrm{S}}\left(\hat{\rho}_{\mathrm{S}} \ln \hat{\rho}_{\mathrm{S}} \right) .   
\end{equation}
Evaluated on the statistical mixture~\eqref{eq:statistical:mixture}, it gives
\begin{equation}
 S_{\mathrm{S}} = - \sum_i p_i \ln p_i\, ,   
\end{equation}
which vanishes only for pure states and is positive otherwise, with maximal value $\ln d_{\mathrm{S}}$. Other measures of decoherence have been proposed~\cite{Zurek:2003zz,Horodecki:2009zz,Modi:2012baj,Streltsov:2016iow,Schlosshauer:2019ewh,Martin:2022kph} that capture different features of the system and how it is entangled with the environment. These measures are however only partial indicators, they do not necessarily describe how a particular measurement is affected by the presence of an environment (for instance, in \cite{Martin:2021znx,Martin:2022kph}, a class of systems is studied whose purity asymptotes zero while some Bell inequalities become maximally violated). Ultimately, the complete description of the state accessible through the system's observables is the reduced density matrix~\eqref{eq:intro:partial:trace} itself.

Let us also note that, if $\{\hat{A}_i\}$ denotes an orthonormal basis of the system observables in the sense that $\mathrm{Tr}_{\mathcal{H}_\mathrm{S}}(\hat{A}_i \hat{A}_j)=\delta_{ij}$, then $\hat{\rho}_{\mathrm{S}}=\sum_i \langle \hat{A}_i\rangle \hat{A}_i$ and
\begin{equation}
\label{eq:intro:purity:observables}
\gamma_{\mathrm{S}} = \sum_i \left\langle \hat{A}_i \right\rangle^2 .
\end{equation}
In other words, the purity, like the reduced state itself, is entirely determined by the expectation values of the observables the system gives access to. 
This remark will be the starting point of the algebraic generalisation discussed below.

\subsection{The system is not always a tensor factor}
\label{sec:intro:failures}

The construction sketched above relies on a crucial assumption, namely that the ``system'' can be identified with a tensor factor of the global Hilbert space. In other words, the observables of the system need to be of the form $\hat{A}\otimes\hat{1}_{\mathrm{E}}$ in a tensor-product decomposition~\eqref{eq:intro:TPS}. However, the observables one naturally associates with a ``system'' do not necessarily define a tensor factor, and the partial trace~\eqref{eq:intro:partial:trace} may be either ill-defined or not unique. Let us give a few examples.

\subsubsection{Identical particles}
For a collection of $N$ identical particles, the state space is not the tensor product $\mathcal{H}_1^{\otimes N}$ of single-particle Hilbert spaces, but its symmetric (for bosons) or antisymmetric (for fermions) subspace. Since the particles cannot be labelled, ``particle number one'' is not an observable, and tracing out all particles but one is not physically meaningful. In particular, the formal entanglement induced by (anti-)symmetrisation does not correspond to any operationally accessible correlation~\cite{Schliemann:2001rtw,Ghirardi:2002hap,Eckert:2002inq,Benatti:2020xgb}. One may instead work in second quantisation and consider modes (\textsl{e.g.}~spatial regions or Fourier modes, whose observables are generated by the corresponding creation and annihilation operators) rather than particles as subsystems. For bosons, the Fock space then factorises into modes. For fermions, however, creation and annihilation operators associated with distinct modes anticommute rather than commute, so that operators attached to disjoint sets of modes do not commute in general, and the would-be subsystems do not form tensor factors~\cite{Zanardi:2002pwt,Banuls:2007odu,Friis:2013mya,Balachandran:2013hga,Killoran:2014snn}.

\subsubsection{Canonical transformations: boundary terms and reference frames}
\label{sec:Limitations:Canonical}

Even when a tensor-product structure exists, it is not necessarily unique. For instance, adding a total time derivative $\mathrm{d}F/\mathrm{d}t$ to the Lagrangian leaves the equations of motion unchanged, but it redefines the canonical momenta~\cite{Grain:2019vnq,Braglia:2024zsl,Gundhi:2024vjq}. If $F$ depends on both system and environment variables, the new momentum of the system involves environment variables, which amounts to a canonical transformation that mixes system and environment. The tensor-product structure thus differs in the two descriptions, hence the purity~\eqref{eq:intro:purity} depends on which boundary terms have been kept in the action~\cite{Stokes:2020guf,Stokes:2023vkd} (an explicit example is discussed in \cref{sec:intro:example}). Such boundary terms are ubiquitous in the action of cosmological perturbations, which leads to ambiguities~\cite{Sou:2022nsd,Ning:2023ybc,Burgess:2025dwm,Lu:2026dzi} that we address in a companion paper.

Canonical transformations that mix system and environment also arise when changing quantum reference frames. Indeed, when a theory is invariant under a symmetry (for instance translations, or time reparametrisations) and no external reference frame is available, only relational quantities, defined with respect to other quantum degrees of freedom, are physical~\cite{Aharonov:1967zza,Bartlett:2006tzx}. Consider for instance three particles $A$, $B$ and $C$ on a line, with translation-invariant dynamics, so that only relative positions are observable. Relative to $A$, the configuration is described by $q_B=x_B-x_A$ and $q_C=x_C-x_A$, and the Hilbert space factorises into $B\otimes C$. Relative to $C$, it is described by $q'_A=-q_C$ and $q'_B=q_B-q_C$, and it factorises into $A\otimes B$. The two descriptions are related by a linear canonical transformation. 
Consider a state in which, relative to $A$, particle $B$ has a definite position $b$, while particle $C$ is in a superposition of two positions $c_1$ and $c_2$. This state is a product state, and the purity of $B$ is one. Relative to $C$, however, the same state reads $(|{-c_1}\rangle_A|b-c_1\rangle_B+|{-c_2}\rangle_A|b-c_2\rangle_B)/\sqrt{2}$, which is maximally entangled, and the purity of $B$ is one half. Whether ``particle $B$'' appears coherent or decohered thus depends on the frame in which it is described~\cite{Giacomini:2017zju,Vanrietvelde:2018pgb}. This has been dubbed the ``quantum relativity of subsystems''~\cite{AliAhmad:2021adn,Castro-Ruiz:2021vnq}. 

\subsubsection{Local subsystems}
A natural way to define a system in field theory is to consider the degrees of freedom contained in a given region of space, and to look for a splitting $\mathcal{H}=\mathcal{H}_{\mathrm{region}}\otimes\mathcal{H}_{\mathrm{rest}}$. Such a splitting does not exist in general, for the following reasons. First, in quantum field theory, the operators attached to a bounded region cannot be represented as acting on one factor of any tensor decomposition of the Hilbert space (in technical terms, they form a von-Neumann algebra of type~III)~\cite{Haag:1963dh,Haag:1996hvx,Yngvason:2004uh,Witten:2018zxz}.
As a consequence, there is no reduced density matrix for a region, even though the expectation values of all local observables are well defined. Second, in gauge theories such as electromagnetism, the Gauss law ties the electric flux through the boundary of the region to the charge it contains. This flux can be measured equally well from inside and from outside: it belongs to both sides. 
The physical Hilbert space therefore does not factorise into inside and outside~\cite{Buividovich:2008gq,Donnelly:2011hn,Casini:2013rba,Ghosh:2015iwa}, and a partial trace can only be defined after enlarging it with additional ``edge modes'' at the boundary, in a non-unique way~\cite{Donnelly:2016auv}.
Third, the quantities one has access to in practice are coarse grained (fields smeared over finite regions, collective variables, long-wavelength modes), and they generally do not act on a single factor of any tensor decomposition either~\cite{Kofler:2007haj,Kabernik:2019jko}, so that there is no ``coarse-grained Hilbert space'' that remains after tracing out the rest. Finally, in gravity, an even more fundamental difficulty arises: diffeomorphism invariance forbids the existence of physical observables strictly localised in a region~\cite{Donnelly:2015hta,Giddings:2019hjc}. Observables must instead be defined relative to something else (a boundary, an observer, other fields)~\cite{Witten:2021unn,Chandrasekaran:2022cip,Witten:2023qsv,Liu:2025krl}, and they therefore extend beyond any given region.

\subsection{The algebraic-decoherence program}
\label{sec:intro:algebraic}

The situations reviewed above share a common feature: what is physically well defined is not a Hilbert space for the system, but a set of observables that can be measured on it, \ie~questions one can ask about it~\cite{Zanardi:2001zz,Barnum:2004zz,Zanardi:2004zz,Balachandran:2013cq,Cotler:2017abq,Carroll:2020gme}.
This suggests reformulating the decoherence program by taking this set of observables, rather than a tensor factor, as the definition of the system. This is the viewpoint of algebraic quantum theory~\cite{Haag:1963dh,Haag:1996hvx}, in which the observables of a subsystem generate an \emph{algebra} $\mathcal{A}$: a set of operators closed under linear combinations, products and Hermitian conjugation. If $\mathcal{B}(\mathcal{H})$ denotes the set of operators acting on the Hilbert space $\mathcal{H}$, $\mathcal{A}\subset\mathcal{B}(\mathcal{H})$.

The key observation is then that \cref{eq:intro:reduced:state:property} can be read as a definition of the reduced state that does not require any factorisation. Indeed, given the global state $\hat{\rho}$, one can regard it as a linear map $\tilde{\rho}:\mathcal{B}(\mathcal{H})\to \mathbb{C}$ that assigns to every observable $\hat{O}$ its expectation value: $\tilde{\rho}(\hat{O})=\langle \hat{O}\rangle_{\rho}=\mathrm{Tr}_{\mathcal{H}}(\hat{\rho} \hat{O})$. The state probed by the sub-algebra $\mathcal{A}$ is then given simply by the restriction of this map to $\mathcal{A}$:
\begin{equation}
\label{eq:map}
\begin{aligned}
\tilde{\rho}|_{\mathcal{A}}:\ &\mathcal{A} \to \mathbb{C}\\
& \hat{A} \mapsto \mathrm{Tr}_{\mathcal{H}}(\hat{\rho} \hat{A})
\end{aligned}
\quad .
\end{equation}
This restriction of the global state to $\mathcal{A}$ is always well defined, whatever the structure of $\mathcal{A}$. When the Hilbert space factorises and $\mathcal{A}$ is the algebra of operators of the form $\hat{A}\otimes\hat{1}_{\text{E}}$, it contains exactly the same information as the reduced density matrix~\eqref{eq:intro:partial:trace}, so that the standard program is recovered.

However, unlike the set of operators acting on a tensor factor, $\mathcal{A}$ may have a non-trivial centre, \ie~it may contain elements other than multiples of the identity that commute with all of $\mathcal{A}$ (this is notably the case for gauge theories and coarse-grained observables). It may also fail to commute with the observables of the rest of the world (as for fermions). 

The algebraic formulation~\cite{Hepp:1972ii,Blanchard:2003wer,Landsman:2005de,Castagnino:2008zz} makes explicit what the ambiguities of \cref{sec:intro:failures} really are: different choices of what we call the system correspond to different algebras $\mathcal{A}$, and different algebras genuinely ask different physical questions. Within this framework, the purity can be generalised along the lines of \cref{eq:intro:purity:observables}, which measures how well the expectation values of the observables in $\mathcal{A}$ can be accounted for by a pure state. Decoherence is then the dynamical process by which, as the system interacts with the rest of the world, the global state restricted to $\mathcal{A}$ becomes increasingly mixed, \ie~the observables of the system lose their ability to reveal interference. 

\subsection{An explicit example}
\label{sec:intro:example}

Before implementing the above program in concrete terms, let us introduce a toy example that belongs to the class mentioned in \cref{sec:Limitations:Canonical} and that will serve as a benchmark for testing the ability of algebraic decoherence to remove ambiguities related to the presence of boundary terms. We consider two uncoupled harmonic oscillators described by the Lagrangian 
\begin{equation}
    \mathcal{L}=\frac{1}{2}\left(\dot{x}^2-x^2\right)+\frac{1}{2}\left(\dot{y}^2-y^2\right)+\frac{\dd}{\dd t}(\alpha xy)\, ,
    \label{lagrangien intro}
\end{equation}
to which a total-derivative term controlled by $\alpha(t)$ has been added.
The canonical momenta are given by $p_x=\dot{x}+\alpha y$ and $ p_y=\dot{y}+\alpha x$, hence the Legendre transformation gives the Hamiltonian:
\begin{equation}
\begin{split}
    H[x,p_x,y,p_y;t] =& \frac{1}{2}\left(x^2+p_x^2 +y^2+ p_y^2\right) - \alpha(xp_y + yp_x)
\\ &+ \frac{\alpha^2}{2}(x^2 + y^2) - \dot{\alpha}xy\,.
\end{split}
\label{intro hamil}
\end{equation}
In the Heisenberg picture, the time evolution of the quantum operators $(\hat{x},\hat{p}_x,\hat{y},\hat{p}_y)$ reproduces the classical equations of motion
\begin{equation}
\begin{cases}
\dot{x}=p_x-\alpha y \\
    \dot{p}_x=-(1+\alpha^2)x+\dot{\alpha}y+\alpha p_y\\
\dot{y}=p_y-\alpha x \\
    \dot{p}_y=-(1+\alpha^2)y+\dot{\alpha}x+\alpha p_x
\end{cases}
\end{equation}
whose combination gives second-order equations that are independent of the boundary term:
$\ddot{x}+x=0$ and $\ddot{y}+y=0$, as expected. Despite the fact that the boundary term couples the oscillators in the definition of their momenta, it cancels out from the (Euler-Lagrange) equations of motion and leaves the physics invariant.

Let us now apply the program of decoherence by partial trace outlined in \cref{sec:intro:standard} to the toy model \eqref{lagrangien intro}, where the oscillator $x$ is the ``system'' and the oscillator $y$ is the ``environment''. 
At the initial time $t_0$, we place the system in the ground state $\ket{0_x}\ket{0_y}$ of the Hamiltonian, where $\ket{0_x}$ and $\ket{0_y}$ are the vacuum states of each oscillator.\footnote{
We take $\alpha(t_0)=0$, so that the ground state is the product $|0_x\rangle|0_y\rangle$ for every choice of boundary term. Any $\alpha$-dependence in the results therefore cannot come from different initial states. Hereafter, interactions are always switched on after $t_0$, so that the initial state is always the free vacuum.\label{footnote:alpha:0}}

In the Schrödinger picture, the full density matrix $\hat{\rho}(t)$ remains pure and Gaussian since the theory is linear. The reduced density matrix $\hat{\rho}_x^{\mathrm{PT}}(t)=\mathrm{Tr}_{\mathcal{H}_y}[\hat{\rho}(t)]$ is also Gaussian, hence its purity $\gammax$ is given by~\cite{Serafini:2003ke}
\begin{equation}
    \gammax=\frac{1}{\sqrt{4\text{detCov}(\hat{x},\hat{p}_x)}}
\end{equation}
and its von-Neumann entropy by
\begin{equation}
\label{eq:entropy:purity:single:Gaussian:mode}
S_x^{\mathrm{PT}}=\frac{\operatorname{arctanh}\gamma_x^{\mathrm{PT}}}{\gamma_x^{\mathrm{PT}}}+\ln\frac{\sqrt{1-\left(\gamma_x^{\mathrm{PT}}\right)^2}}{2\gamma_x^{\mathrm{PT}}}\, ,
\end{equation}
where 
\begin{equation}
\text{Cov}(\hat{x},\hat{p}_x)=\begin{pmatrix}
\langle \hat{x}^2\rangle & \frac{1}{2}\langle \hat{x}\hat{p}_x+\hat{p}_x \hat{x}\rangle \\
\frac{1}{2}\langle \hat{x}\hat{p}_x+\hat{p}_x \hat{x}\rangle & \langle \hat{p}_x^2\rangle
\end{pmatrix}
\end{equation}
is the covariance matrix of $(\hat{x},\hat{p}_x)$ in the state $\hat{\rho}$. Hereafter, the superscript PT denotes quantities computed in the partial-trace approach.

The Hamiltonian~\eqref{intro hamil} can be diagonalised~\cite{Grain:2019vnq} by working with $\tilde{\boldsymbol{Z}}=(x,p_x-\alpha y,y, p_y-\alpha x)$, in terms of which $\tilde{H}[x,\tilde{p}_x,y,\tilde{p}_y] = \left(x^2+\tilde{p}_x^2 +y^2+\tilde{p}_y^2\right)/2$. This leads to $\mathrm{Cov}(\hat{\tilde{\boldsymbol{Z}}}) = \mathbb{I}_4/2$, hence, in terms of ${\boldsymbol{Z}}=(x,p_x, y, p_y)$, 
\begin{equation}
  \text{Cov}(\hat{\boldsymbol{Z}})
  = \frac{1}{2}
  \begin{pmatrix}
    1 & 0 & 0 & \alpha \\
    0 & \alpha^2+1 & \alpha & 0 \\
    0 & \alpha & 1 & 0 \\
    \alpha & 0 & 0 & \alpha^2+1
  \end{pmatrix} .
\end{equation}
The upper-left block of the above is nothing but $\mathrm{Cov}(\hat{x},\hat{p}_x)$, which gives
\begin{equation}
    \gammax=\frac{1}{\sqrt{1+\alpha^2}}
    \label{purity intro}
\end{equation}
and
\begin{equation}
\label{entropy intro}
S_x^{\mathrm{PT}}=\sqrt{1+\alpha^2}\,\operatorname{arcsinh}\left(\frac{1}{|\alpha|}\right)+\ln\left(\frac{|\alpha|}{2}\right) \,.  
\end{equation}
The result depends on $\alpha$, while the physics should not, hence the quantities we have computed cannot properly capture ``decoherence of the $x$ oscillator''.
\vskip10pt

The reason why the system's purity and entropy depend on the boundary term is that the canonical momentum used to describe it, $p_x=\dot{x}+\alpha y$, also does. As a consequence, \cref{purity intro} does not contradict the fact that observables cannot depend on $\alpha$: by changing $\alpha$, one changes the definition of the system $(x,p_x)$, and different systems can obviously feature different purities. 

In practice, changing $\alpha$ corresponds to performing a canonical transformation. The way a physical setup is bi-partitioned into system and environment is thus not invariant under generic canonical transformations, as further discussed in \cite{Martin:2021znx,Martin:2022kph}. In particular, setting $\alpha=0$ amounts to transforming $\boldsymbol{Z}\to\tilde{\boldsymbol{Z}}=(x,\tilde{p}_x=\dot{x},y,\tilde{p}_y=\dot{y})$, which precisely removes the boundary term and makes the Hamiltonian uncoupled. Accordingly, $\gammax=1$ in this case. 

The partial-trace program thus relies on the choice of specific canonical momenta, which selects a bipartition. Canonical momenta are not physical observables per se: they appear as phase-space coordinates in the Hamiltonian formalism, but there is no preferred set of such coordinates. This leads to ambiguities that are inherent to that approach. 
\vskip10pt

One may argue that, in the above example, one set of canonical momenta appears more natural than others, namely the one corresponding to $\alpha=0$. Indeed, in that case $\tilde{p}_x$ reduces to the velocity $\dot{x}$ and does not involve $y$, hence it provides a natural parametrisation of what one would call the ``$x$ sector''~\cite{Gundhi:2024vjq}. Since the theory~\eqref{lagrangien intro} is fundamentally non-interacting, it is also compatible with having a pure state for the system. 

However, in interacting theories it is not always possible to redefine canonical momenta such that they only involve the system's configuration and velocity variables. For instance, in the theory $\mathcal{L}=(\dot{x}^2-x^2)/2 + (\dot{y}^2-y^2)/2+f(\dot{x},y)$, $p_x=\dot{x}+\partial_{\dot{x}}f(\dot{x},y)$ depends on $y$. One can redefine $p_x$ by adding a total derivative to the Lagrangian, $\mathcal{L}\to\mathcal{L}+\dd F(x,y,t)/\dd t$, leading to $p_x\to p_x + \partial_x F(x,y,t)$. If $f$ is not linear in $\dot{x}$, $\partial_{\dot{x}}f+\partial_x F$ cannot be set to zero, hence $p_x$ necessarily involves $y$. As a consequence, there is no bipartition of the Hilbert space $\mathcal{H}=\mathcal{H}_x \otimes \mathcal{H}_y$ along which $\mathcal{H}_x$ describes $x$ and $\dot{x}$ only. 

If we insist that the system's observables are its position and velocity at a given time~\cite{Gundhi:2024vjq}, which together specify its classical state, this precludes the use of the partial-trace program to assess its purity, and rather suggests using the algebraic approach, with $\mathcal{A}$ being the algebra generated by $\hat{x}$ and $\hat{\dot{x}}$.

The goal of this paper is to show how this can be done in practice, and to illustrate the algebraic approach on a few toy examples. It is organised as follows. In \cref{sec:Algebraic_Decoh:Finite_Dim}, we provide a general overview of the algebraic approach in finite dimensions. In \cref{sec3}, as a first application, we discuss the case of two qubits, both with and without interactions. \Cref{sec4} considers coupled harmonic oscillators, which leads us to extend the construction of \cref{sec:Algebraic_Decoh:Finite_Dim} to infinite-dimensional setups. This allows us to settle the model~\eqref{lagrangien intro} discussed above and to find results that are independent of any boundary term, but also to investigate interacting theories, both with linear and non-linear interactions. We present our conclusions in \cref{sec:conclusion}, and end the article with a few appendices to which technical details are deferred.

\section{The algebraic approach to quantum decoherence: an overview in finite dimension}
\label{sec:Algebraic_Decoh:Finite_Dim}

Let us start by defining algebras in mathematical terms. An algebra $\mathcal{A}$ over $\mathbb{C}$ is a complex vector space on which there is a notion of multiplication compatible with addition in the sense that $a(b+c)=ab+ac$ for $a,b,c\in\mathcal{A}$. When the multiplication is associative and there exists an anti-linear map $*:\mathcal{A}\rightarrow\mathcal{A}$ satisfying $(a^*)^*=a$ and $(ab)^*=b^*a^*$ for all $a,b\in\mathcal{A}$, the algebra $\mathcal{A}$ is called an $*$-algebra. For a set of operators $\hat{O}_1,\ldots,\hat{O}_N$, we denote by $\mathrm{alg}(\hat{O}_1,\ldots,\hat{O}_N)$ the algebra they generate; it consists of polynomials in the operators $\hat{O}_1,\ldots,\hat{O}_N$ without constant terms. We also denote by $\text{span}(\hat{O}_1,\ldots,\hat{O}_N)$ the linear space generated by the operators $\hat{O}_1,\ldots,\hat{O}_N$.

\subsection{General Idea}
\label{sec:general:idea}

In quantum physics, $*$-algebras naturally appear when considering the set of operators acting on a Hilbert space. The antilinear map is then given by the dagger $\dagger$, while multiplication is simply operator multiplication, corresponding to composition.
In this section, we focus on finite-dimension Hilbert spaces, for which all linear operators are automatically bounded.
We thus denote by $\mathcal{B}(\mathcal{H})$ the algebra of bounded operators acting on $\mathcal{H}$.
All $*$-algebras $\mathcal{A}$ considered in this section can be viewed as $*$-subalgebras of $\mathcal{B}(\mathcal{H})$, \ie~linear subspaces $\mathcal{A}\subset\mathcal{B}(\mathcal{H})$ that are closed under multiplication and taking the adjoint. One can show that they are necessarily unital, meaning that they have a unique identity element $\hat{1}_\mathcal{A}$.\footnote{\label{footnote:identity}Let $\hat A_1,\dots,\hat A_m$ be a basis of $\mathcal A$ as a vector space. Set $\hat H=\sum_k \hat A_k^\dagger\hat A_k\in\mathcal A$. It is a Hermitian operator so it has a spectral decomposition. Let $\hat P$ be the projector along $\ker\hat H$ and onto $(\ker \hat H)^\perp$, the orthogonal of $\ker \hat{H}$. Then $\hat P\in\mathcal A$: indeed, by Lagrange interpolation there is a polynomial $L$ with $L(0)=0$ and $L(\lambda)=1$ on the nonzero eigenvalues $\lambda$ of $\hat H$. Since $L$ has no constant term, $L(\hat H)\in\mathcal A$, and $L(\hat H)=\hat P$. But, $\ker\hat H\subset\ker\hat A_k$ for every $k$. Indeed, if $\hat H|\psi\rangle=0$ then $0=\langle\psi|\hat H|\psi\rangle=\sum_k\|\hat A_k|\psi\rangle\|^2$. Hence $\hat A_k(\hat 1_{\mathcal{H}}-\hat P)=0$, and by linearity $\hat A(\hat 1_{\mathcal{H}}-\hat P)=0$ for all $\hat A\in\mathcal A$, \ie~$\hat A\hat P=\hat A$. Taking the adjoint and using $\hat A^\dagger\in\mathcal A$ gives $\hat P\hat A=\hat A$. So $\hat P$ is an identity element of $\mathcal A$. Such an element is necessarily unique so finally $\hat 1_{\mathcal A}=\hat P$.} Note however that $\hat 1_{\mathcal A}$ may not coincide with the identity $\hat{1}_{\mathcal{H}}$ on $\mathcal{H}$, since $\hat{1}_{\mathcal{H}}$ may not belong to the $*$-subalgebra $\mathcal{A}$ . In the following, we will simply refer  to algebras and subalgebras when we mean $*$-algebras and $*$-subalgebras, omitting the $*$ for simplicity.
\vskip10pt

In a finite-dimensional Hilbert space $\mathcal{H}\simeq\mathbb{C}^d$, observables on $\mathcal{H}$ generate the so-called \textit{algebra of observables},\footnote{The name comes from the fact that the algebra is generated by observables, but this does not mean that every operator in the algebra is itself an observable. In particular, the algebra contains operators that are not necessarily Hermitian.} which is nothing but $\mathcal{B}(\mathcal{H})\simeq M_d(\mathbb{C})$. A general quantum state is described by a positive semi-definite ($\mathrm{Tr}_\mathcal{H}(\hat{\rho} \hat{O} \hat{O}^\dagger)\geq 0\ \forall \hat{O}\in\mathcal{B}(\mathcal{H})$) Hermitian matrix $\hat{\rho}\in\mathcal{B}(\mathcal{H})$ of unit trace, called a density matrix. From the latter, one can compute all the expectation values of observables $\hat{O}\in\mathcal{B}(\mathcal{H})$ in the quantum state described by $\hat{\rho}$ via $\langle \hat{O}\rangle=\mathrm{Tr}_{\mathcal{H}}(\hat{\rho} \hat{O})$, where $\mathrm{Tr}_{\mathcal{H}}$ denotes the trace on $\mathcal{H}$.
In practice, we may not have access to all observables acting on $\mathcal{H}$, and we may only be able to perform a restricted set of measurements, corresponding to a subset of observables. These accessible observables generate a subalgebra $\mathcal{A}\subset\mathcal{B}(\mathcal{H})$ that we will call the \textit{algebra of accessible observables}. In this approach, the ``system'' is thus not defined by a factor of the Hilbert space, but rather by a set of observables that describe it.

The aim of the algebraic approach to decoherence is then to associate with the map $\tilde{\rho}\vert_{\mathcal{A}}$ defined in \cref{eq:map} a density matrix $\hat{\rho}_{\mathcal{A}}$ that describes the quantum state we can effectively probe through the measurements of the observables in $\mathcal{A}$, and compute its decoherence indicators.

This proceeds in three steps:
\begin{enumerate}
\item Construct the \emph{minimal} (in the sense of smallest dimension) Hilbert space $\mathcal{H}_{\mathcal{A}}$ such that $\mathcal{A}\subset \mathcal{B}(\mathcal{H}_{\mathcal{A}})$.
\item Find the positive semi-definite element $\hat{\rho}_{\mathcal{A}}$ of $\mathcal{A}$ that reproduces all observations performed in the algebra of accessible observables on the full state $\hat{\rho}$, \ie~such that
\begin{equation}
\begin{aligned}
    \label{eq:Tr:cond}
\tilde{\rho}\vert_{\mathcal{A}}(\hat{A}) = &
\mathrm{Tr}_{\mathcal{H}}(\hat{\rho} \hat{A})
\\ =& 
\mathrm{Tr}_{\mathcal{H}}(\hat{1}_{\mathcal{A}}\hat{\rho} )
\mathrm{Tr}_{\mathcal{H}_{\mathcal{A}}}(\hat{\rho}_{\mathcal{A}} \hat{A})  ,\quad \forall \hat{A}\in\mathcal{A}\, . \kern-1em     \end{aligned}
    \end{equation}
The above implies that $\hat{\rho}_{\mathcal{A}}$ provides a realisation of the map $\tilde{\rho}\vert_{\mathcal{A}}$. It can be understood in terms of conditional probabilities: since $\hat{A}$ does not have support outside $\mathcal{H}_{\mathcal{A}}$, its expectation value in the state $\hat{\rho}$ is given by the probability $\mathrm{Tr}_{\mathcal{H}}( \hat{1}_{\mathcal{A}} \hat{\rho})$ that the state lies in $\mathcal{H}_{\mathcal{A}}$, multiplied by its expectation value $\mathrm{Tr}_{\mathcal{H}_A}(\hat{\rho}_{\mathcal{A}} \hat{A})$ \emph{conditioned} on this event. Note that evaluating \cref{eq:Tr:cond} with $\hat{A}=\hat{1}_{\mathcal{A}}$ leads to $\mathrm{Tr}_{\mathcal{H}_A}(\hat{\rho}_{\mathcal{A}})=1$, \ie~it is consistent with the state being properly normalised on $\mathcal{H}_A$.
\item  Evaluate the purity and von-Neumann entropy (or any other decoherence indicator) as 
\begin{equation}
\begin{aligned} 
\label{eq:purity:HA}
\gamma_{\mathcal{A}}\equiv &\, \mathrm{Tr}_{\mathcal{H}_{\mathcal{A}}}(\hat{\rho}_{\mathcal{A}}^2) \, ,  \\
S_{\mathcal{A}}\equiv & - \mathrm{Tr}_{\mathcal{H}_{\mathcal{A}}}(\hat{\rho}_{\mathcal{A}}\ln \hat{\rho}_{\mathcal{A}})\, .
\end{aligned}
\end{equation}

\end{enumerate}
Minimality in step 1 ensures that $\gamma_{\mathcal{A}}=1$ and $S_{\mathcal{A}}=0$ if and only if $\hat{\rho}_{\mathcal{A}}$ is pure (\ie~$\hat{\rho}_{\mathcal{A}}^2=\hat{\rho}_{\mathcal{A}}$), and that $\gamma_{\mathcal{A}}$ and $S_{\mathcal{A}}$ reduce to the standard purity and entropy when $\mathcal{A}$ is the set of operators acting on a tensor factor.
Under these conditions both $\hat{\rho}_{\mathcal{A}}$ and $\mathcal{H}_{\mathcal{A}}$ are unique (up to unitary equivalence for  $\mathcal{H}_{\mathcal{A}}$). 

\subsection{Construction of the reduced state}

To obtain $\hat{\rho}_{\mathcal{A}}$ from  $\hat{\rho}$, we need to understand the structure of the algebra $\mathcal{A}$. This structure will indeed make transparent which sectors of the Hilbert space are actually probed by the observables in $\mathcal{A}$. This will allow us to define a reduced density matrix acting on these sectors and compute its purity.

\subsubsection{Central decomposition}

First, the algebra $\mathcal{A}$ can be decomposed according to the structure of its centre $\mathcal{Z}(\mathcal{A})$, which corresponds to the subalgebra of the operators in $\mathcal{A}$ that commute with all other operators in $\mathcal{A}$: 
\begin{equation}
\mathcal{Z}(\mathcal{A})=\{\hat{Z}\in\mathcal{A}|\hat{Z}\hat{A}=\hat{A}\hat{Z}\, ,\  \forall \hat{A}\in\mathcal{A}\}\, .    
\end{equation}
One can show~\cite{Davidson:1996cab,Beny:2020pjh} that there exists a family of $N$ mutually-orthogonal projectors $\hat{P}_1,\ldots,\hat{P}_N$ (namely $\hat{P}_i\hat{P}_j=\delta_{ij}\hat{P}_i$) that forms a basis of $\mathcal{Z}(\mathcal{A})$ as a vector space: 
\begin{equation}
    \mathcal{Z}(\mathcal{A})=\mathrm{span}(\hat{P}_1,\ldots,\hat{P}_N)\quad\text{with}\quad N=\dim \mathcal{Z}(\mathcal{A})\, .
\end{equation}
Each $\hat{P}_i$ projects onto a Hilbert space $\mathcal{H}_i$. Any operator $\hat{Z}$ in the centre can thus be written as a linear combination of the $\hat{P}_i$, $\hat{Z}=\sum_{i=1}^N z_i\hat{P}_i$ with $z_i\in\mathbb{C}$. When the $z_i$ are distinct and non zero, the operator $\hat{Z}$ is a generator of the centre,\footnote{Any operator of the centre  $\hat{Z}'=\sum_{i=1}^Nz_i'\hat{P}_i$ can be obtained as a linear combination of integer powers $1\leq k \leq N$ of $\hat{Z}$ in this case. Indeed, since the $z_i$ are distinct and non zero, one can introduce the Lagrange polynomial $L$ that satisfies $N+1$ conditions $L(z_i)=z_i'$ for all $i\in[\![1,N]\!]$ and $L(0)=0$. Since $\hat P_i\hat P_j=\delta_{ij}\hat P_i$, one has $\hat Z^k=\sum_i z_i^k\hat P_i$ for $k\geq 1$. One thus finds
$L(\hat Z)=\sum_i L(z_i)\hat P_i=\sum_i z_i'\hat P_i=\hat Z'$.} seen as an algebra
\begin{equation}\mathcal{Z}(\mathcal{A})=\mathrm{alg}(\hat{Z})\, .
\end{equation}
Note that the decomposition $\hat{Z}=\sum_{i=1}^N z_i\hat{P}_i$ is then nothing but the spectral decomposition of $\hat{Z}$, where $z_i$ are its non-zero eigenvalues and $\mathcal{H}_i$ the associated eigenspaces. Therefore, in practice, the projectors $\hat{P}_i$ can be found by identifying a generator $\hat{Z}$ of the centre and by diagonalising it. 

The algebra $\mathcal{A}$ contains an identity operator $\hat{1}_{\mathcal{A}}$,
see footnote~\ref{footnote:identity}. Since it belongs to the centre, it can be expanded as $\hat{1}_{\mathcal{A}}=\sum_{i=1}^Nc_i\hat{P}_i$. Multiplying by $\hat{P}_{j}$, one finds $\hat{P}_j=\sum_i c_i\hat{P}_i\hat{P}_j=c_j\hat P_j$, hence $c_j=1$ for all $j$ and
\begin{equation}
\hat{1}_{\mathcal{A}}=\sum_{i=1}^N\hat{P}_i\, .
 \end{equation}
As mentioned above, if $\mathcal{A}$ does not saturate $\mathcal{B}(\mathcal{H})$, $\hat{1}_{\mathcal{A}}$ does not coincide with the identity $\hat{1}_{\mathcal{H}}$. In that case, the eigenspaces $\mathcal{H}_i$ do not sum up to $\mathcal{H}$, and the complement to $\oplus_{i=1}^{N}\mathcal{H}_i$ is an independent sector $\mathcal{H}_{d_0}$ that corresponds to the kernel of $\hat{Z}$. It is also the common kernel of all the $\hat{P}_i$, or equivalently the kernel of $\hat{1}_{\mathcal{A}}$ on $\mathcal{H}$:
\begin{equation}  
\label{eq:Hd0}
\mathcal{H}_{d_0}=\ker\hat{Z}=\bigcap_{i=1}^N\text{ker}\hat{P}_i=\ker\hat{1}_{\mathcal{A}}\, .
\end{equation}  
The identity of $\mathcal{A}$ equals the identity on $\mathcal{H}$ if and only if $\mathcal{H}_{d_0}=\{0\}$.

Then, any operator $\hat{A}\in\mathcal{A}$ can be decomposed as
\begin{align}
\label{eq:A:decomp:Proj}
\hat{A}&=\hat{1}_{\mathcal{A}}\hat{A}=\sum_{i=1}^N\hat{P}_i\hat{A}=\sum_{i=1}^N\hat{P}_i^2\hat{A}=\sum_{i=1}^N\hat{P}_i\hat{A}\hat{P}_i\, ,
\end{align} where we have used that $\hat{P}_i$ commutes with $\hat{A}$ since it lies in the centre of $\mathcal{A}$. Each $\hat{P}_i\hat{A}\hat{P}_i$ can be viewed as an operator in $\mathcal{B}(\mathcal{H}_i)$, upon formally restricting its domain and codomain to $\mathcal{H}_i$.  This results in the following two mutual decompositions, called the \textit{central decomposition} or \textit{Wedderburn decomposition}:
\begin{equation}
\label{central decompo}
\begin{cases}
 \mathcal{H}\simeq \mathcal{H}_1\oplus \ldots\oplus\mathcal{H}_N\oplus\mathcal{H}_{d_0}\, , \\
\mathcal{A}\simeq\mathcal{A}_1\oplus\ldots\oplus\mathcal{A}_N\oplus 0_{d_0}\,. 
\end{cases}
\end{equation}
Each algebra $\mathcal{A}_i=\hat{P}_i\mathcal{A}\hat{P}_i=\{\hat{P}_i\hat{A}\hat{P}_i,\ \hat{A}\in\mathcal{A}\}$ has a trivial centre $\mathcal{Z}(\mathcal{A}_i)=\mathbb{C}\hat{1}_{\mathcal{H}_i}$ and corresponds to operators acting on the smaller Hilbert space $\mathcal{H}_i$. These smaller algebras $\mathcal{A}_i$ are called \textit{factors}, and the $\mathcal{H}_i$ spaces are often referred to as {\textit{superselection sectors}}.
To the independent sector $\mathcal{H}_{d_0}$ on which $\mathcal{A}$ vanishes, we formally associate the null algebra $0_{d_0}$.

\subsubsection{Generalised bipartite decomposition}

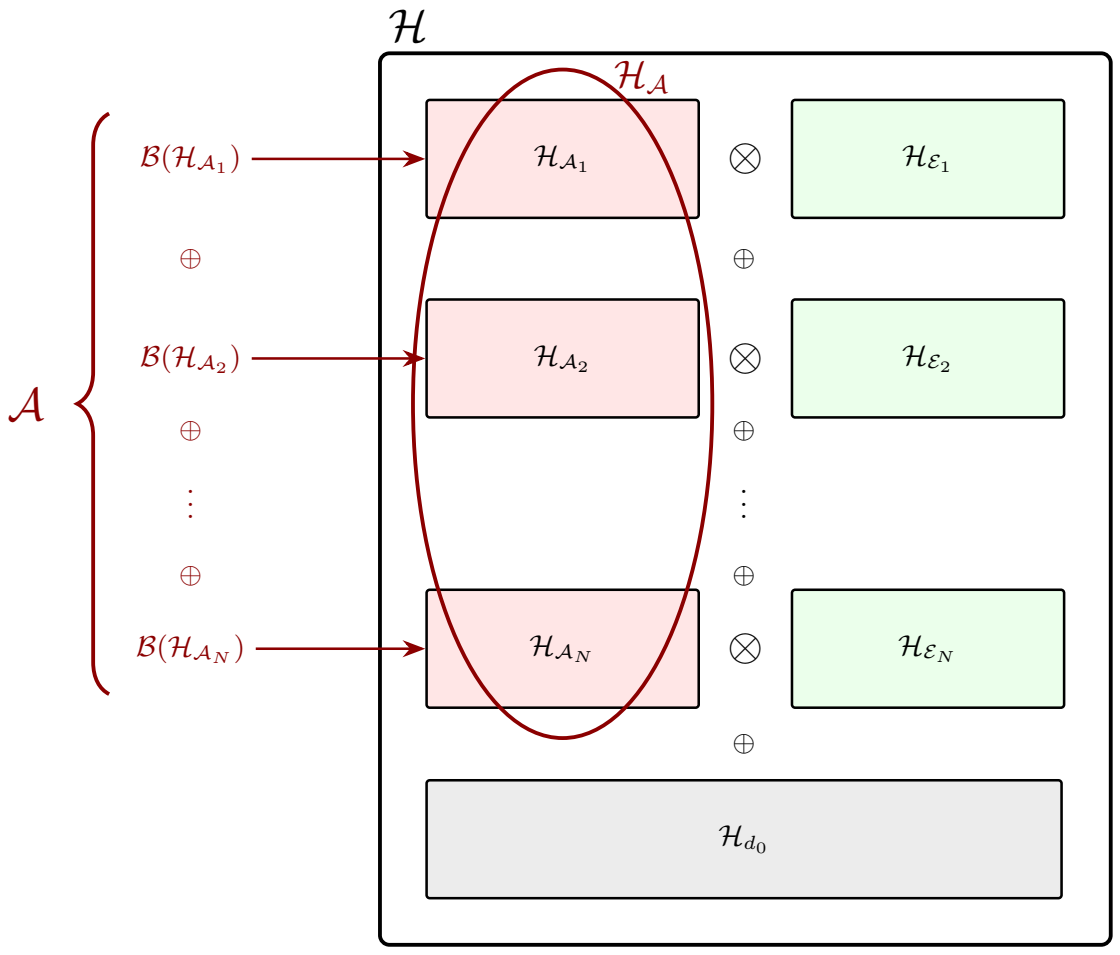
\begin{figure}
\scalebox{0.6}{
\begin{tikzpicture}[
    blk/.style={draw, thick, minimum height=1.3cm, minimum width=\wblk cm, rounded corners=1pt},
    bA/.style={blk, fill=red!10},
    bE/.style={blk, fill=green!8},
    bD/.style={blk, minimum width=7cm, fill=gray!15},
    red arrow/.style={-{Stealth[length=2.5mm]}, darkred, thick}
]

\foreach \y/\i in {0/1, -2.2/2, -5.4/N} {
    \node[bA] (A-\i) at (0,\y) {$\mathcal{H}_{\mathcal{A}_\i}$};
    \node[bE, right=1cm of A-\i] (E-\i) {$\mathcal{H}_{\mathcal{E}_\i}$};
    \node at ($(A-\i.east)!0.5!(E-\i.west)$) {\Large $\otimes$};
}

\node at (\xotimes,-3.7)  {$\vdots$};
\node at (\xotimes,-1.1)  {$\oplus$};
\node at (\xotimes,-3.0)  {$\oplus$};   
\node at (\xotimes,-4.6)  {$\oplus$};
\node at (\xotimes,-6.45) {$\oplus$};

\node[bD] (D) at (\xotimes,-7.5) {$\mathcal{H}_{d_0}$};

\node[draw, very thick, inner sep=0.5cm, rounded corners=3pt,
      fit=(A-1)(E-1)(A-N)(E-N)(D)] (H) {};
\node[anchor=south west] at (H.north west) {\Large $\mathcal{H}$};

\draw[darkred, very thick]
    (0,-2.7) ellipse ({\wblk/2*1.1} and {3.35*1.1});

\foreach \y/\i in {0/1, -2.2/2, -5.4/N} {
    \node[darkred] (B-\i) at (\xB,\y) {$\mathcal{B}(\mathcal{H}_{\mathcal{A}_\i})$};
    \draw[red arrow] (B-\i.east) -- (A-\i.west);
}
\node[darkred] at (\xB,-3.7) {$\vdots$};

\node[darkred] at (\xB,-1.1) {$\oplus$};
\node[darkred] at (\xB,-3.0) {$\oplus$};   
\node[darkred] at (\xB,-4.6) {$\oplus$};

\draw[darkred, very thick, decorate,
      decoration={brace, amplitude=10pt}]
    (-5,-5.9) -- (-5,0.5);
\node[darkred, anchor=east] at (-5.6,-2.7) {\Large $\mathcal{A}$};

\node[darkred, anchor=south west, inner sep=2pt] at (0.49,0.65)
    {\large $\mathcal{H}_{\mathcal{A}}$};

\end{tikzpicture}}
\caption{Generalised bipartite decomposition~\eqref{eq:General:Decomposition} and realisation of the algebra~\eqref{eq:algebra:realisation}.}
\label{fig:general:decomposition}
\end{figure}

Algebras with trivial centres can be further decomposed as (see \eg~lemma 2.2 of \cite{Beny:2020pjh})
\begin{equation}
\mathcal{A}_i \simeq \mathcal{B}({\mathbb{C}^{n_i}})\otimes\hat{1}_{m_i}   \, ,
\label{eq:local:bipartition}
\end{equation}
which corresponds to a bipartite tensorial factorisation $\mathcal{H}_i\simeq \mathcal{H}_{\mathcal{A}_i}\otimes\mathcal{H}_{\mathcal{E}_i}$, where $\mathcal{H}_{\mathcal{A}_i}=\mathbb{C}^{n_i}$ and $\mathcal{H}_{\mathcal{E}_i}=\mathbb{C}^{m_i}$ with $n_i m_i =\dim(\mathcal{H}_i)$, and  $\hat{1}_{m_i}$ refers to the identity $\hat{1}_{\mathcal{E}_i}$ on $\mathcal{H}_{\mathcal{E}_i}$. 
Together with \cref{central decompo}, this leads to the general decompositions
\begin{align}
\boxed{\begin{cases}
\mathcal{H}\simeq\Big[\oplus_{i=1}^N\Big(\mathcal{H}_{\mathcal{A}_i} \otimes\mathcal{H}_{\mathcal{E}_i}\Big)\Big]\oplus\mathcal{H}_{d_0}\, , \\
    \mathcal{A}\simeq \Big[\oplus_{i=1}^N\mathcal{B}(\mathcal{H}_{\mathcal{A}_i})\otimes \hat{1}_{\mathcal{E}_i}\Big]\oplus 0_{d_0}\, ,
\end{cases}}
\label{eq:General:Decomposition}
\end{align}
sketched in \cref{fig:general:decomposition}. 

The algebra of accessible observables $\mathcal{A}$ does not probe the Hilbert spaces $\mathcal{H}_{\mathcal{E}_i}$ on which all operators in $\mathcal{A}$ act trivially, while it fully probes the spaces $\mathcal{H}_{\mathcal{A}_i}$ in the sense that every operator in  $\mathcal{B}(\mathcal{H}_{\mathcal{A}_i})$ can be obtained as the restriction of an operator in $\mathcal{A}$. Therefore, the $\mathcal{H}_{\mathcal{E}_i}$ can be interpreted as Hilbert spaces associated with inaccessible ``environment'' degrees of freedom, while the $\mathcal{H}_{\mathcal{A}_i}$ describe the degrees of freedom accessible through the algebra $\mathcal{A}$. In that respect, the structure~\eqref{eq:General:Decomposition} generalises the usual bipartition~\eqref{eq:intro:TPS} between a system Hilbert space and an environment Hilbert space of the partial-trace program. Here,  we have instead $N$ independent sectors $\mathcal{H}_i$, each of which further splits into a system-environment bipartition.

For these reasons, the sectors $\mathcal{H}_{\mathcal{E}_i}$ together with $\mathcal{H}_{d_0}$ can be disregarded, allowing us to see the operators in $\mathcal{A}$ as acting on the reduced Hilbert space $\mathcal{H}_{\mathcal{A}}\equiv\oplus_{i=1}^N\mathcal{H}_{\mathcal{A}_i}$,
\begin{align}
\label{eq:algebra:realisation}
  \mathcal{A}  &\simeq \oplus_{i=1}^N\mathcal{B}(\mathcal{H}_{\mathcal{A}_i}) \subset  \mathcal{B}(\mathcal{H_\mathcal{A}})\, .
\end{align}
Note that $\mathcal{A}$ does not, in general, coincide with the full operator algebra $\mathcal{B}(\mathcal{H}_{\mathcal{A}})$, but rather corresponds to the subalgebra of block-diagonal operators that preserve each subspace $\mathcal{H}_{\mathcal{A}_i}$. It is of dimension $\sum_{i=1}^N n_i^2$ while $\mathcal{B}(\mathcal{H}_{\mathcal{A}})$ is of dimension $(\sum_{i=1}^N n_i)^2$.
By construction, $\mathcal{H}_A$ is the minimal Hilbert space on which the algebra $\mathcal{A}$ can be realised, and step 1 of \cref{sec:general:idea} is complete.

To summarise, any element of $\mathcal{A}$ can be viewed either as an operator in $\mathcal{B}(\mathcal{H})$ acting on $\mathcal{H}$, or, equivalently, as a block-diagonal operator in $\oplus_{i=1}^N\mathcal{B}(\mathcal{H}_{\mathcal{A}_i})$ acting on $\mathcal{H}_{\mathcal{A}}$. This one-to-one correspondence is formally given by:
\begin{equation}
\label{eq:xx}
\begin{split}
 &\Big[\oplus_{i=1}^N \left(\hat{A}_{\mathcal{A}_i}\otimes \hat{1}_{\mathcal{E}_i}\right)\oplus0_{d_0 }\Big]\in \mathcal{A}\subset\mathcal{B}(\mathcal{H}) \\
 \longleftrightarrow& \Big[\oplus_{i=1}^N \hat{A}_{\mathcal{A}_i} \Big]\in\oplus_{i=1}^N\mathcal{B}(\mathcal{H}_{\mathcal{A}_i}) \subset  \mathcal{B}(\mathcal{H_\mathcal{A}}) \, .
\end{split}
\end{equation}

\subsubsection{Reduced state}

We are now in a position to introduce the reduced density matrix $\hat{\rho}_{\mathcal{A}}$. Since we can only probe the reduced Hilbert space $\mathcal{H}_{\mathcal{A}}$ through the block-diagonal operators $\oplus_{i=1}^N\mathcal{B}(\mathcal{H}_{\mathcal{A}_i})$, it must belong to this class of operators. 
Moreover, it has to be Hermitian and positive semi-definite, and it has to satisfy \cref{eq:Tr:cond}. In \cref{demo rhoA}, we check that these conditions are satisfied by
\begin{align} 
\boxed{\hat{\rho}_{\mathcal{A}}=\frac{1}{\mathrm{Tr}_{\mathcal{H}}(\hat{1}_{\mathcal{A}}\hat{\rho} )}\bigoplus_{i=1}^N\mathrm{Tr}_{\mathcal{H}_{\mathcal{E}_i}}(\hat{P}_i\hat{\rho} \hat{P}_i)\, .} 
\label{rhoA formule}
\end{align}
This formula can be understood heuristically. The full density matrix $\hat{\rho}$ gives rise to operators $\hat{P}_i\hat{\rho} \hat{P}_i$ acting on the superselection sectors $\mathcal{H}_i$. Within each of them, a bipartite structure $\mathcal{H}_{\mathcal{A}_i}\otimes\mathcal{H}_{\mathcal{E}_i}$ is recovered, as in the usual situation of the partial-trace program. One can thus trace over the environment degrees of freedom  $\mathcal{H}_{\mathcal{E}_i}$ in each sector, which leads to $\mathrm{Tr}_{\mathcal{H}_{\mathcal{E}_i}}(\hat{P}_i\hat{\rho} \hat{P}_i)$. Then, $\hat{\rho}_{\mathcal{A}}$ is obtained by collecting all sectors in a direct sum, normalised to unit trace, and this gives \cref{rhoA formule}, which completes step 2 of \cref{sec:general:idea}. 
\vskip10pt

The above considerations suggest introducing a reduced density matrix for each sector $i$ by normalising $\mathrm{Tr}_{\mathcal{H}_{\mathcal{E}_i}}(\hat{P}_i\hat{\rho} \hat{P}_i)$:
\begin{equation} \hat{\rho}_{\mathcal{A}_i}\equiv\frac{\mathrm{Tr}_{\mathcal{H}_{\mathcal{E}_i}}(\hat{P}_i\hat{\rho} \hat{P}_i)}{\mathrm{Tr}_{\mathcal{H}_{\mathcal{A}_i}}[\mathrm{Tr}_{\mathcal{H}_{\mathcal{E}_i}}(\hat{P}_i\hat{\rho} \hat{P}_i)]}=\frac{\mathrm{Tr}_{\mathcal{H}_{\mathcal{E}_i}}(\hat{P}_i\hat{\rho} \hat{P}_i)}{\mathrm{Tr}_{\mathcal{H}_{i}}(\hat{P}_i\hat{\rho} \hat{P}_i)}\, .
\end{equation}
The normalisation factor reads $\mathrm{Tr}_{\mathcal{H}_{i}}(\hat{P}_i\hat{\rho} \hat{P}_i)=\mathrm{Tr}_{\mathcal{H}}(\hat{P}_i\hat{\rho} \hat{P}_i)=\mathrm{Tr}_{\mathcal{H}}(\hat{\rho} \hat{P}_i^2)=\mathrm{Tr}_{\mathcal{H}}(\hat{\rho} \hat{P}_i)$ which is nothing but the probability of measuring the eigenvalue $z_i$ of the generator operator $\hat{Z}$ in the state $\hat{\rho}$. In this sense, $\hat{\rho}_{\mathcal{A}_i}$ can be interpreted as the reduced density matrix conditioned on the measurement outcome $z_i$. \Cref{rhoA formule} can then be rewritten in terms of $\hat{\rho}_{\mathcal{A}_i}$ as
\begin{equation}   
\label{eq:rhoA:rhoAi}
\boxed{\hat{\rho}_{\mathcal{A}}=\bigoplus_{i=1}^N\  p_i  \hat{\rho}_{\mathcal{A}_i} \, ,}
\end{equation}
or equivalently using matrix notation as
\begin{equation}
  \hat{\rho}_{\mathcal{A}} 
  =
  \begin{tikzpicture}[baseline=(M.center)]
    \matrix (M) [
      matrix of math nodes,
      left delimiter={(}, right delimiter={)},
      nodes={minimum height=0.64cm, minimum width=1.2cm,
             inner sep=0.8pt, anchor=center, font=\small},
      row sep=0pt, column sep=0pt
    ] {
      p_1\hat{\rho}_{\mathcal{A}_1} & 0 & \cdots & 0 \\
      0 & p_2\hat{\rho}_{\mathcal{A}_2} & \ddots & \vdots \\
      \vdots & \ddots & \ddots & 0 \\
      0 & \cdots & 0 & p_N\hat{\rho}_{\mathcal{A}_N} \\
    };

    \draw[Latex-Latex, line width=0.32pt]
      ([xshift=5mm,yshift=-0.56mm]M-1-4.north east) --
      ([xshift=5mm,yshift=0.56mm]M-1-4.south east)
      node[midway, right=0.8mm, font=\small] {$\mathcal{H}_{\mathcal{A}_1}$};

    \draw[Latex-Latex, line width=0.32pt]
      ([xshift=5mm,yshift=-0.56mm]M-2-4.north east) --
      ([xshift=5mm,yshift=0.56mm]M-2-4.south east)
      node[midway, right=0.8mm, font=\small] {$\mathcal{H}_{\mathcal{A}_2}$};

    \node at ([xshift=5mm]M-3-4.east) [right=0.8mm, font=\small] {$\vdots$};

    \draw[Latex-Latex, line width=0.32pt]
      ([xshift=5mm,yshift=-0.56mm]M-4-4.north east) --
      ([xshift=5mm,yshift=0.56mm]M-4-4.south east)
      node[midway, right=0.8mm, font=\small] {$\mathcal{H}_{\mathcal{A}_N}$};
  \end{tikzpicture}
\end{equation}
where 
\begin{equation}
\label{eq:pi}
p_i=\frac{\mathrm{Tr}_{\mathcal{H}}(\hat{\rho} \hat{P}_i)}{\mathrm{Tr}_{\mathcal{H}}(\hat{\rho}\hat{1}_{\mathcal{A}} )}    
\end{equation}
corresponds to the probability of measuring $z_i$ given that $\hat{\rho}$ lies in $\oplus_{i=1}^N\mathcal{H}_i$. The $p_i$ form a classical probability distribution since $p_i\geq0$ and $\sum_ip_i=1$.  This is because any generator $\hat{Z}$ of the centre behaves as a classical variable since it commutes with all observables. Therefore, the system probed by the algebra $\mathcal{A}$ is described by a classical distribution of quantum states, and in this sense it is a hybrid quantum/classical system~\cite{Zurek:1982ii,Wightman:1990kq,Giulini:1994zh,Landsman:2005de,Bartlett:2006tzx,Piani:2008zz,Giulini:2007fn,Modi:2012baj,Beny:2020pjh}. Its statistics is encoded by a classical distribution $p_i$, and once a measurement of the centre has been performed, if it returned the outcome $z_i$ then the quantum state becomes $\hat{\rho}_{\mathcal{A}_i}$. Note that when the extra sector $\mathcal{H}_{d_0}$ is absent, $\mathrm{Tr}_{\mathcal{H}}(\hat{\rho}\hat{1}_{\mathcal{A}} )=1$ in \cref{eq:Tr:cond,eq:pi}. This will be the case in the applications considered below.
\vskip10pt

Finally, inserting \cref{eq:rhoA:rhoAi} into \cref{eq:purity:HA}, one obtains
\begin{align}  
\label{eq:purity:finite:dimension}
 \boxed{\gamma_{\mathcal{A}}=\sum_{i=1}^Np_i^2\gamma_{\mathcal{A}_i}
\, ,\quad\text{where}\quad
\gamma_{\mathcal{A}_i}\equiv\mathrm{Tr}_{\mathcal{H}_{\mathcal{A}_i}}(\hat{\rho}_{\mathcal{A}_i}^2)\, .
}
\end{align}
The $\gamma_{\mathcal{A}_i}$ are the purities of the reduced density matrices that describe each sector $\mathcal{H}_{\mathcal{A}_i}$. There are thus two contributions to decoherence: each conditioned density matrix $\hat{\rho}_{\mathcal{A}_i}$ may be mixed, and the classical distribution of these conditioned states may be ``mixed'' as well. 
This can be better seen in the von-Neumann entropy of the reduced state:
\begin{align}
\boxed{     S_{\mathcal{A}}= S_{\mathrm{vN}}[p]+ \sum_i p_iS_{\mathrm{vN}}[\hat{\rho}_{\mathcal{A}_i}]\, ,}
\label{eq:SvN:decomposition}
\end{align}
where $S_{\mathrm{vN}}[p] = - \sum_i p_i \ln(p_i)$ and $S_{\mathrm{vN}}[\hat{\rho}_{\mathcal{A}_i}] = - \mathrm{Tr}{\mathcal{H}_{\mathcal{A}_i}}[\hat{\rho}_{\mathcal{A}_i}\ln \hat{\rho}_{\mathcal{A}_i}]$. The two contributions appear clearly: the von-Neumann entropy of the classical distribution $p$ and the average of the von-Neumann entropies of the conditioned density matrices $\hat{\rho}_{\mathcal{A}_i}$ over this classical distribution.
This completes step 3 of \cref{sec:general:idea}.
\vskip10pt

\subsection{Reduction to the partial-trace program}
\label{sec:reduction:to:PT}

If the Hilbert space can be factorised as in \cref{eq:intro:TPS}, one can choose the algebra of accessible observables to be $\mathcal{A}=\mathcal{B}(\mathcal{H}_{\mathrm{S}})\otimes\hat{1}_{\mathcal{H}_{\mathrm{E}}}$. Then, the centre of $\mathcal{A}$ is trivial, $\mathcal{Z}(\mathcal{A})=\mathbb{C}\hat{1}_{\mathcal{H}}$. The central decomposition involves only one sector with projector $\hat{P}_1=\hat{1}_{\mathcal{H}}$ and the bipartite structure is given by the factorisation of the Hilbert space: $\mathcal{H}_{\mathcal{A}_1}=\mathcal{H}_{\mathrm{S}}$ and $\mathcal{H}_{\mathcal{E}_1}=\mathcal{H}_{\mathrm{E}}$. Therefore, the reduced Hilbert space $\mathcal{H}_{\mathcal{A}}$ is given by $\mathcal{H}_{\mathcal{A}}=\mathcal{H}_{\mathrm{S}}$ and \cref{rhoA formule} becomes $\hat{\rho}_{\mathcal{A}}=\mathrm{Tr}_{\mathcal{H}_{\mathrm{E}}}(\hat{P}_1\hat{\rho} \hat{P}_1)=\mathrm{Tr}_{\mathcal{H}_{\mathrm{E}}}(\hat{\rho})$. One thus recovers the reduced density matrix~\eqref{eq:intro:partial:trace} of the partial-trace procedure outlined in \cref{sec:intro:standard}.

\section{Application I: two qubits}
\label{sec3}

The aim of this section is to illustrate the algebraic approach outlined in \cref{sec:Algebraic_Decoh:Finite_Dim} with the minimal example of two qubits described by a four-dimensional Hilbert space 
\begin{equation}
\mathcal{H}=\mathcal{H}_1\otimes\mathcal{H}_2=\mathbb{C}^2\otimes\mathbb{C}^2\, .
\end{equation} 
The observables are built from the Pauli operators $\hat{X}_1,\hat{Y}_1,\hat{Z}_1\in\mathcal{B}(\mathcal{H}_1)$ acting on qubit $1$ and $\hat{X}_2,\hat{Y}_2,\hat{Z}_2\in\mathcal{B}(\mathcal{H}_2)$ acting on qubit $2$. They generate the algebra of observables $\mathcal{B}(\mathcal{H})=\mathcal{B}(\mathcal{H}_1)\otimes \mathcal{B}(\mathcal{H}_2)=M_{2}(\mathbb{C})\otimes M_{2}(\mathbb{C})$. 
We consider the situation where we can only measure $\hat{X}_1$ at different times, hence the algebra of accessible observables is 
\begin{equation}
\mathcal{A}=\mathrm{alg}(\hat{X}_1,\hat{\dot{X}}_1)\, ,
\end{equation} 
where $\hat{\dot{X}}_1=i[\hat{H},\hat{X}_1]$ is the velocity operator associated to $\hat{X}_1$.

\subsection{Two uncoupled qubits}
\label{sec:Qubits:Uncoupled}

\begin{figure}[t]
\centering
\begin{tikzpicture}[>=Latex, font=\small]

  \blochc{(0,0)}{1}{red!70!black}{red!70!black}{red!70!black}
  \bloch{(4,0)}{2}

  \node at (0,-1.5) {qubit 1};
  \node at (4,-1.5) {qubit 2};

\end{tikzpicture}
\caption{Two uncoupled qubits, each represented by a Bloch sphere. The red axes are those entering the algebra $\mathcal{A}$ of accessible observables, generated by $\hat X_1$ and $\hat{\dot X}_1=\omega_1\hat Z_1$. It is the full algebra of qubit~1, so the algebraic approach reduces to the partial trace over qubit~2.}
\label{fig:two_qubits_uncoupled}
\end{figure}
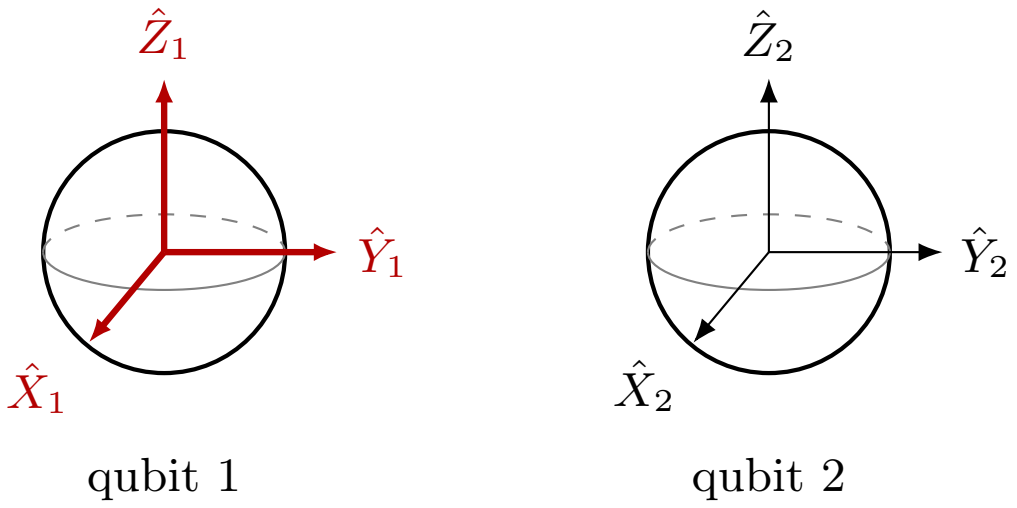

We first examine the case sketched in \cref{fig:two_qubits_uncoupled} where the qubits are uncoupled and driven by the Hamiltonian
\begin{equation}
    \hat{H}=\frac{\omega_1}{2}\hat{Y}_1+\frac{\omega_2}{2}\hat{Y}_2\, .
\end{equation}
Then, 
\begin{equation}
\hat{\dot{X}}_1=i[\hat{H},\hat{X}_1]=\omega_1\hat{Z}_1\, ,
\end{equation}
so $\mathcal{A} = \mathrm{alg}(\hat{X}_1,\hat{Z}_1)$. Therefore, $\hat{Y}_1\propto[\hat{X}_1,\hat{Z}_1]$ also lies in $\mathcal{A}$, which is thus nothing but the algebra of operators acting on the first qubit: 
\begin{equation}
\mathcal{A}=\mathcal{B}(\mathcal{H}_1)\otimes\hat{1}_{\mathcal{H}_2}\, .
\end{equation}
We are in the situation where the algebraic approach reduces to the partial-trace program, as described in \cref{sec:reduction:to:PT}. The reduced density matrix is given by $\hat{\rho}_{\mathcal{A}}=\mathrm{Tr}_{\mathcal{H}_2}(\hat{\rho})$, and if $\hat{\rho}$ is initially a product state, then the reduced density matrix $\hat{\rho}_{\mathcal{A}}$ is pure at any time.

\subsection{Coupled qubits}
\label{sec:coupled:qubits}

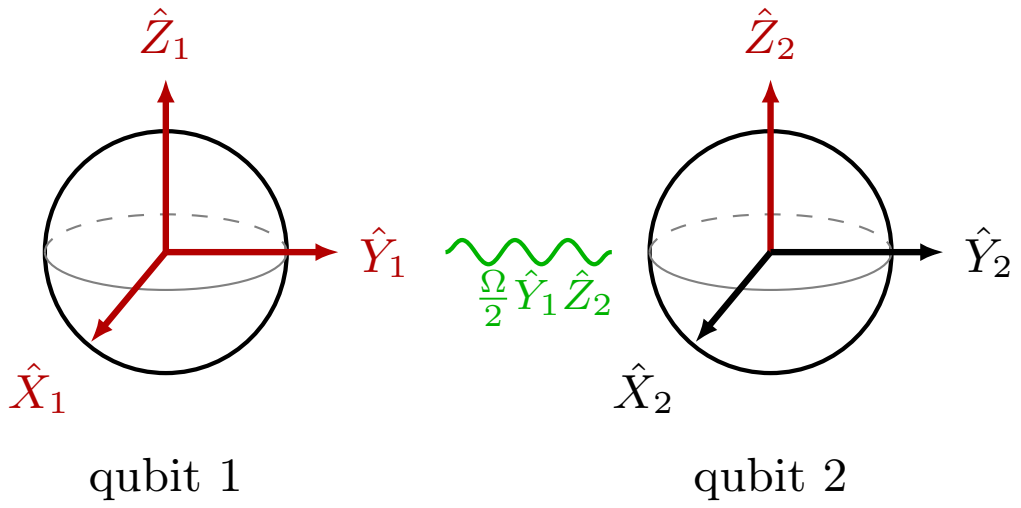
\begin{figure}[t]
\centering
\begin{tikzpicture}[>=Latex, font=\small]
  \blochc{(0,0)}{1}{red!70!black}{red!70!black}{red!70!black}
  \blochc{(4,0)}{2}{black}{black}{red!70!black}

  \draw[decorate, decoration={snake, amplitude=0.8mm, segment length=3.5mm},
        thick, green!70!black] (1.85,0) -- (2.95,0);
  \node[green!70!black, font=\footnotesize] at (2.5,-0.3)
    {$\tfrac{\Omega}{2}\hat Y_1\hat Z_2$};

  \node at (0,-1.5) {qubit 1};
  \node at (4,-1.5) {qubit 2};
\end{tikzpicture}
\caption{Two coupled qubits. The coupling $\Omega$ (wavy green line) makes $\hat{\dot X}_1=\omega_1\hat{Z_1}+ {\Omega}\hat{Z_1}\hat{Z_2}$ depend on $\hat Z_2$. The red axes are those entering the algebra $\mathcal{A}$ of accessible observables, generated by $\hat X_1$ and $\hat{\dot X}_1$, $\mathcal{A}$ extends over qubit~2 and is no longer local to qubit~1.}
\label{fig:two_qubits_coupled}
\end{figure}

We now add an explicit interaction between the two qubits:
\begin{equation}
\label{eq:Hamiltomian:coupled:Qubits}
\hat H=\frac{\omega_1}{2}\hat Y_1+\frac{\omega_2}{2}\hat Y_2
+\frac{\Omega}{2}\hat Y_1\hat Z_2\, .
\end{equation}
The model is sketched in \cref{fig:two_qubits_coupled}, and leads to
\begin{equation}
\hat{\dot{X}}_1= i[\hat H,\hat X_1]=\omega_1\hat{Z_1}+ {\Omega}\hat{Z_1}\hat{Z_2}\, . 
\end{equation}
From $\hat{X}_1$ and $\hat{\dot{X}}_1$, one can construct other operators that belong to $\mathcal{A}$. In particular, one can show that when $\Omega\neq0$, $\hat{Z}_2$ is in $\mathcal{A}$, and that when $\Omega\neq\pm\omega_1$, $\hat{Y}_1$ and $\hat{Z}_1$ are also in $\mathcal{A}$.\footnote{With $u={\Omega}/{\omega_1}$, one has $\hat{\dot{X}}_1=\omega_1\hat{Z_1} (1+u\hat Z_2)$. The nested commutator 
$[\hat{Z}_1(1+u \hat{Z}_2),[\hat{Z}_1(1+u \hat{Z}_2),\hat{X}_1]]  =4\hat{X}_1(1+u^2+2u \hat{Z}_2)$ belongs to the algebra,
and by multiplying by $\hat{X}_1$ one finds $4(1+u^2+2u \hat{Z}_2)\in \mathcal{A}$.
This implies that $\hat{Z}_2\in \mathcal{A}$ when $u\neq0$. Moreover when $u\neq \pm1$, $(1-u \hat{Z}_2)/(1-u^2)$ is an inverse of the operator $1+u \hat{Z}_2$ that belongs to $\mathcal{A}$. Therefore, $\hat{Z}_1=\hat{Z}_1(1+u\hat{Z}_2)(1-u \hat{Z}_2)/(1-u^2)\in \mathcal{A}$, and $\hat{Y}_1\propto [\hat{X}_1,\hat{Z}_1]\in\mathcal{A}$ just follows.} 
This leads to
\begin{align}
\mathcal{A}=\mathrm{alg}\left(\hat{X}_1,\hat{Y}_1,\hat{Z}_1,\hat{Z}_2\right)
\end{align}
when $\Omega\notin\{-\omega_1,0,\omega_1\}$, which we will assume from now on.

Since $\hat{Z}_2$ commutes with $\hat{X}_1$, $\hat{Y}_1$ and $\hat{Z}_1$, and given that raising $\hat{Z}_2$ to a positive integer power can only give $\hat{Z}_2$ or $\hat{1}_{\mathcal{H}_2}$, any element $\hat{A} \in \mathcal{A}$ can be uniquely written as
\begin{equation}
\begin{split}
\label{vector space decomp}
\hat{A}=\hat{A}_1+\hat{B}_1\hat{Z}_2
\end{split}
\end{equation}
where $\hat{A}_1$ and $\hat{B}_1$ belong to $\mathcal{B}(\mathcal{H}_1)$.
The centre of the algebra is generated by $\hat{Z}_2$ and spanned by the orthogonal projectors\footnote{We label the projectors by $\pm$ instead of $i=1,2$ in order to refer more transparently to the associated outcomes $Z_2=\pm1$.} $\hat{P}_+$ and $\hat{P}_-$ that project onto the eigenspaces $\mathcal{H}_{\pm}=\mathcal{H}_1\otimes\mathbb{C}\ket{Z_2=\pm1}$ of $\hat{Z}_2$:
\begin{align}
\mathcal{Z}(\mathcal{A})=\mathrm{alg}(\hat{Z}_2)=\text{span}(\hat{P}_+,\hat{P}_-)\, ,
\end{align}
where 
\begin{align}
    \hat{P}_+&\equiv\hat{1}_1\otimes \ket{\hat{Z}_2=1}\bra{\hat{Z}_2=1}\, ,\\
    \hat{P}_-&\equiv\hat{1}_1\otimes \ket{\hat{Z}_2=-1}\bra{\hat{Z}_2=-1}\, .
\end{align}
The Hilbert space $\mathcal{H}$ can then be decomposed as
\begin{equation}
\label{eq:H:Hpm:Qubits}
\mathcal{H}=\mathcal{H}_+\oplus\mathcal{H}_-\, ,
\end{equation}
to which corresponds, according to \cref{eq:A:decomp:Proj}, the following decomposition of any operator $\hat{A}\in\mathcal{A}$:
\begin{equation}
\label{eq:A:decomp:Proj:Qubits}
\begin{split}
    \hat{A} &=\hat{P}_+\hat{A}\hat{P}_++\hat{P}_-\hat{A}\hat{P}_-\, ,
\end{split}
\end{equation} where $\hat{P}_+\hat{A}\hat{P}_+$ acts on $\mathcal{H}_+$ and $\hat{P}_-\hat{A}\hat{P}_-$ acts on $\mathcal{H}_-$.
The algebra $\mathcal{A}$ is thus the sum of two factors:
\begin{equation}
    \mathcal{A}\simeq \mathcal{A}_+\oplus\mathcal{A}_- \quad \text{with} \quad \mathcal{A}_\pm=\hat{P}_\pm\mathcal{A}\hat{P}_\pm\, .
\end{equation}
This is the central decomposition, see \cref{central decompo}.
Note that since $\mathcal{H}_{d_0}=\{0\}$, $\hat{1}_{\mathcal{A}}=\hat{1}_{\mathcal{H}}$, hence $\mathrm{Tr}_{\mathcal{H}}(\hat{1}_{\mathcal{A}}\hat{\rho} )=1$, see the remark below \cref{eq:Hd0}.

We now want to identify the bipartite tensorial structure of each factor $\mathcal{A}_\pm$ in order to identify the ``system'' and ``environment'' sectors.
Inserting \cref{vector space decomp} into \cref{eq:A:decomp:Proj:Qubits}, one finds
\begin{equation} 
\begin{split}\hat{A}=&\ \hat{A}_+\otimes\ket{\hat{Z}_2=1}\bra{\hat{Z}_2=1}\\
& +\hat{A}_-\otimes\ket{\hat{Z}_2=-1}\bra{\hat{Z}_2=-1}\, ,
\end{split}
\end{equation}
where $\hat{A}_\pm=\hat{A}_1\pm \hat{B}_1$ and we have used that $\hat{P}_+\hat{Z}_2\hat{P}_+=\hat{P}_+$ and $\hat{P}_-\hat{Z}_2\hat{P}_-=-\hat{P}_-$. 
The operators $\hat{A}_\pm\in \mathcal{B}(\mathcal{H}_1)=M_2(\mathbb{C}^2)$ are arbitrary so this proves the following algebra isomorphism:
\begin{align}
   \mathcal{A} & \simeq  \left[\mathcal{B}(\mathcal{H}_1)\otimes \hat{1}_{\mathbb{C}}\right]\oplus
 \left[\mathcal{B}(\mathcal{H}_1)\otimes \hat{1}_{\mathbb{C}}\right]\, .
\end{align}
One may thus replace $\mathcal{H}_{\pm}=\mathcal{H}_1\otimes\mathbb{C}\ket{\hat{Z}_2=\pm1}$ in \cref{eq:H:Hpm:Qubits},
\begin{equation}
    \mathcal{H}\simeq \left(\mathcal{H}_1\otimes\mathbb{C}\ket{\hat{Z}_2=1}\right)\oplus \left(\mathcal{H}_1\otimes\mathbb{C}\ket{\hat{Z}_2=-1}\right) .
\end{equation}
This allows us to identify the system sectors as being the two Hilbert spaces $\mathcal{H}_1$, while the environment sectors are the one-dimensional spaces $\mathbb{C}\ket{\hat{Z}_2=\pm1}$\footnote{Since the sectors $\mathbb{C}\vert{\hat{Z}_2=\pm1}\rangle$ are one-dimensional, $\mathcal{B}(\mathcal{H}_1)\otimes \hat{1}_{\mathbb{C}}\simeq \mathcal{B}(\mathcal{H}_1\otimes \mathbb{C}\vert\hat{Z}_2=1\rangle)$. One can thus see them either as ``environment'' sectors on which the algebra acts trivially, or as belonging to the system's Hilbert space probed by $\mathcal{A}$. Both viewpoints are equivalent but we will stick to the former, in the spirit of the general development of \cref{sec:Algebraic_Decoh:Finite_Dim}.\label{footnote:env:sys}}. The reduced Hilbert space $\mathcal{H}_{\mathcal{A}}$ is therefore given by two copies of $\mathcal{H}_1$:
\begin{equation}  \mathcal{H}_{\mathcal{A}}\equiv\mathcal{H}_1\oplus\mathcal{H}_1\, .
\end{equation}
Using \cref{rhoA formule}, the reduced density matrix $\hat{\rho}_{\mathcal{A}}$ reads
\begin{equation} 
\label{qubit rhoA}\hat{\rho}_{\mathcal{A}}=\mathrm{Tr}_{\mathbb{C}\ket{\hat{Z}_2=1}}(\hat{P}_+\hat{\rho} \hat{P}_+)\oplus\mathrm{Tr}_{\mathbb{C}\ket{\hat{Z}_2=-1}}(\hat{P}_-\hat{\rho} \hat{P}_-)\, .
\end{equation}
Introducing the density matrices $\hat{\rho}_{\mathcal{A}+}$ and $\hat{\rho}_{\mathcal{A}-}$ conditioned on the outcomes $\hat{Z}_2=1$ and $\hat{Z}_2=-1$ respectively, $\hat{\rho}_{\mathcal{A}}$ can be rewritten as:
\begin{equation} \boxed{\hat{\rho}_{\mathcal{A}}=p_+\hat{\rho}_{\mathcal{A}+}\oplus p_-\hat{\rho}_{\mathcal{A}-}\, ,}
\end{equation}
where $p_\pm=\mathrm{Tr}_{\mathcal{H}}(\hat{\rho} \hat{P}_\pm)$ is the probability that $\hat{Z}_2=\pm1$, and $\hat{\rho}_{\mathcal{A}\pm}=\frac{1}{p_{\pm}}\mathrm{Tr}_{\mathbb{C}\ket{Z_2=\pm1}}(\hat{P}_\pm\hat{\rho}\hat{P}_\pm)$, see \cref{eq:rhoA:rhoAi}.
The purity and entropy of $\hat{\rho}_{\mathcal{A}}$ are thus given by
\begin{align} 
\gamma_{\mathcal{A}}= &\,  p_+^2\gamma_{\mathcal{A}+}+p_-^2\gamma_{\mathcal{A}-}\,,\\
S_{\mathcal{A}} = & -p_+\ln p_+-p_-\ln p_-+p_+S_{\mathrm{vN}}[\hat{\rho}_{\mathcal{A}+}]+p_-S_{\mathrm{vN}}[\hat{\rho}_{\mathcal{A}-}] \,,\nonumber
\end{align}
with $\gamma_{\mathcal{A}\pm}=\mathrm{Tr}_{\mathcal{H}_1}(\hat{\rho}_{\mathcal{A}\pm}^2)$, see \cref{eq:purity:finite:dimension}.
\vskip10pt

To proceed, one must specify the global state $\hat{\rho}$ in which the qubits are placed. We consider two possibilities (regardless of the initial state that may give rise to them under dynamical evolution driven by the Hamiltonian~\eqref{eq:Hamiltomian:coupled:Qubits}).
\vskip10pt

\paragraph{$\hat{\rho}=\ket{X_1=1}\bra{X_1=1}\otimes \ket{X_2=1}\bra{X_2=1}$}$ $\\ 

\noindent\Cref{qubit rhoA} leads to $\hat{\rho}_{\mathcal{A}}=\frac{1}{4}(1+\hat{X}_1)$, the conditioned matrices are given by  $\hat{\rho}_{\mathcal{A}^+}=\hat{\rho}_{\mathcal{A}^-}=\frac{1}{2}(1+\hat{X}_1)$ and $p_+=p_-=\frac{1}{2}$. This gives the following purities:

\begin{equation}
\label{qubit choice 1}
\boxed{\begin{split} 
   \gamma_{\mathcal{A}}= & \frac{1}{2}\, , \quad  \quad \gamma_{\mathcal{A}^\pm}=1\, ,\\
   S_{\mathcal{A}} =& \ln 2\, , \quad  \  S_{\mathrm{vN}}[\hat{\rho}_{\mathcal{A}^\pm}]=0 \, .
\end{split}}
\end{equation}

Each of the conditioned states $\hat{\rho}_{\mathcal{A}\pm}$ is pure but the classical mixture $\hat{\rho}_{\mathcal{A}}$ is mixed. In that case, the mixedness comes entirely from the uncertainty about the value of the observable $\hat{Z}_2$ generating the centre. This result differs from the one obtained in the free theory of \cref{sec:Qubits:Uncoupled}: since the global state is factorised, the reduced density matrix $\vert \hat{X}_1=1\rangle \langle\hat{X}_1=1 \vert $ is pure in that case. This is also what the partial-trace program would return. Here, the addition of $\hat{Z}_2$ brings uncertainty about its own value, making the reduced density matrix mixed. 
\vskip10pt

\paragraph{$\hat{\rho}=\ket{X_1=1}\bra{X_1=1}\otimes \ket{Z_2=1}\bra{Z_2=1}$.}$ $\\ 

\noindent \Cref{qubit rhoA} leads to $\hat{\rho}_{\mathcal{A}}=\frac{1}{4}(1+\hat{X}_1+\hat{Z}_2+\hat{X}_1\hat{Z}_2)$. We are left with one conditioned matrix  $\hat{\rho}_{\mathcal{A}^+}=\frac{1}{2}(1+\hat{X}_1)$ 
since $p_-=0$ and $p_+=1$. This gives the following purities:
\begin{equation}
\boxed{\gamma_{\mathcal{A}}=\gamma_{\mathcal{A}+}=1\, ,\quad\quad S_{\mathcal{A}}=S_{\mathrm{vN}}[\hat{\rho}_{\mathcal{A}^+}]=0\, .}
\end{equation}
The configuration is now pure since the uncertainty about the value of $\hat{Z}_2$ has disappeared. This is because qubit $2$ is prepared in the eigenstate $\vert Z_2=1\rangle$ of $\hat{Z}_2$, whereas it was in the state $\ket{X_2=1}=\frac{1}{\sqrt{2}}\left(\ket{Z_2=1}+\ket{Z_2=-1}\right)$ in case \textit{a}, for which $Z_2=1$ and $Z_2=-1$ each occur with probability $1/2$.

\section{Application II: two coupled harmonic oscillators}
\label{sec4}

We now come back to the question raised in \cref{sec:intro:example}, namely the role of boundary terms in continuous-variable systems. The recipe outlined in \cref{sec:Algebraic_Decoh:Finite_Dim} does not directly apply in infinite dimensions, which instead require the use of \textit{von-Neumann algebras}. These are unital $*$-algebras with two additional requirements.

First, they must contain bounded operators only. Second, they must be closed, in the sense that if $(\hat{A}_n)_{n\in\mathbb{N}}$ is a sequence of operators in $\mathcal{A}$ such that the matrix elements of $\hat{A}_n$ converge to those of a bounded operator $\hat{A}\in\mathcal{B}(\mathcal{H})$, \ie~$\bra{\phi}A_n\ket{\phi'}\longrightarrow\bra{\phi}A\ket{\phi'}$ for all $\ket{\phi},\ket{\phi'}\in\mathcal{H}$, then $\hat{A}$ also belongs to $\mathcal{A}$. The physical motivation is that if we can measure the matrix elements of all the $\hat{A}_n$ then we can measure the matrix elements of $\hat{A}$ by taking the limit. In finite dimension, any $*$-subalgebra of $\mathcal{B}(\mathcal{H})$ is closed, while in infinite dimension this has to be imposed as an additional condition.

Von-Neumann algebras are still subject to a central decomposition into a direct sum of factors with trivial centres.
However, the possibility of further decomposing a factor as a tensor product depends on its type. There are three possible types: I, II, III. Factors of type I are isomorphic to the von-Neumann algebra of all bounded operators on some Hilbert space; they are thus those for which the decomposition can be carried further and the program of \cref{sec:Algebraic_Decoh:Finite_Dim} can be implemented. Factors of type II and III are more involved and their structure precludes direct use of these methods.

In what follows, we consider situations where only factors of type I appear. The operators $\hat{x}$ and $\hat{p}_x$ in \cref{sec:intro:example} are not bounded, which can be circumvented by using the Weyl operators $e^{i\eta\hat{x}}$ and $e^{i\xi\hat{p}_x}$ instead. More generally, for Hermitian operators $\hat{O}_1,\ldots,\hat{O}_n$ that may be unbounded, we denote by $\vN (\hat{O}_1,\ldots,\hat{O}_n)$ the von Neumann algebra generated by the corresponding Weyl operators $e^{i\eta \hat{O}_i}$, or equivalently by their spectral projectors. This corresponds exactly to the bounded combinations of $\hat{O}_1,\ldots,\hat{O}_n$. We then say that $\hat{O}_1,\ldots,\hat{O}_n$ are \emph{affiliated} with the algebra $\vN(\hat{O}_1,\ldots,\hat{O}_n)$.

\subsection{Definition of the ``$x$ sector''}

In this first subsection, we present considerations that are independent of the detailed interactions between the two oscillators. We first show that, with $\mathcal{A}=\vN(\hat{x},\hat{p}_x)$, the algebraic and partial-trace approaches give the same result, which depends on the choice of the boundary term. When $\mathcal{A}=\vN(\hat{x},\hat{\dot{x}})$, they differ, and boundary terms cancel out from the algebraic result.

\subsubsection{$\mathcal{A}=\vN(\hat{x},\hat{p}_x)$: the partial-trace and algebraic approaches coincide}

Due to the commutation relation $[\hat{x},\hat{p}_x]=i$, the centre of the algebra is trivial. There is only one projector to consider, which is the identity $\hat{P}_1=\hat{1}_{\mathcal{H}}$, hence there is only one bipartite structure, given by
\begin{equation}
\begin{cases}
\mathcal{H}=\mathcal{H}_x\otimes\mathcal{H}_y\\
\mathcal{A}\simeq\mathcal{B}(\mathcal{H}_x)\otimes\hat{1}_{\mathcal{H}_y}
\end{cases}
\end{equation}
where the operators $\hat{x}$ and $\hat{p}_x$ naturally act on $\mathcal{H}_x\equiv\text{span}(\vert x\rangle,\, x\in\mathbb{R})$. This is why $\mathcal{A}$ acts on the tensor factor $\mathcal{H}_x$ and the reduced density matrix reads
\begin{equation}
\label{alg equals pt} 
\hat{\rho}_{\mathcal{A}}= \mathrm{Tr}_{\mathcal{H}_y}(\hat{P}_1\hat{\rho} \hat{P}_1)=\mathrm{Tr}_{\mathcal{H}_y}(\hat{\rho})=\hat{\rho}_x^{\text{PT}}\, .
\end{equation}
One recovers the reduced density matrix obtained through partial trace over $\mathcal{H}_y$. In that respect, the algebraic approach generalises the partial-trace program, with which it coincides when $\mathcal{A}=\mathcal{B}(\mathcal{H}_x)$. The result depends on the choice of boundary term since it enters the definition of $p_x$, hence of $\mathcal{H}_x$.

\subsubsection{$\mathcal{A}=\vN(\hat{x},\hat{\dot{x}})$: the algebraic approach is independent of boundary terms}

As argued above, if $x$ can be measured at different times, then this suggests that the algebra of accessible operators is the one generated by $\hat{x}$ and by the \textit{velocity operator} $\hat{\dot{x}}$.
In the Lagrangian picture, the latter can be defined by inverting the relations $p_x=\frac{\partial L}{\partial \dot{x}}(x,\dot{x},y,\dot{y})$ and $p_y=\frac{\partial L}{\partial \dot{y}}(x,\dot{x},y,\dot{y})$ to express $\dot{x}=f(x,p_x,y,p_y)$. We then promote this (Weyl ordered, if necessary) classical relation to an operator identity
 $\hat{\dot{x}}\equiv f(\hat{x},\hat{p}_x,\hat{y},\hat{p}_y)$, that defines $\hat{\dot{x}}$. Equivalently, in the Hamiltonian picture, 
\begin{equation}
\label{eq:velocity:def}
    \hat{\dot{x}}\equiv \dot{\hat{x}} = i[\hat{H},\hat{x}]
\end{equation}
corresponds to the Hamiltonian flow of $\hat{x}$. In \cref{app xdot no dep on bound}, we show that the velocity operator is independent of the choice of canonical variables used to compute it, even though its expression in terms of these variables, \ie~the $f$ function in $\hat{\dot{x}}\equiv f(\hat{x},\hat{p}_x,\hat{y},\hat{p}_y)$, does depend on them (hence on the choice of boundary terms). 

In the following subsections, we will investigate three toy models and check explicitly that the reduced state $\hat{\rho}_{\vN(\hat{x},\hat{\dot{x}})}$ and its decoherence indicators such as $\gamma_{\vN(\hat{x},\hat{\dot{x}})}$ and $S_{\vN(\hat{x},\hat{\dot{x}})}$ are indeed independent of boundary terms. We will also compare the results with the ones obtained with the partial-trace procedure. The toy models are introduced in order of increasing complexity. We will see that the first two are so simple that the algebraic approach with $\mathcal{A}=\vN(\hat{x},\hat{\dot{x}})$ reduces to the partial-trace program for a specific choice of canonical momentum. However, that choice is no longer arbitrary, it rather follows from the prescription of the observables one has access to. The third model features non-linear interactions and requires the complete implementation of the program of \cref{sec:Algebraic_Decoh:Finite_Dim}. In that case the algebraic and partial-trace procedures do not coincide, for any choice of canonical momenta.

\subsection{Toy model 1: no interactions}
\label{sec:TM1}

Let us consider again the free model~\eqref{lagrangien intro} introduced in \cref{sec:intro:example}, where the Hamiltonian is given by \cref{intro hamil}. The partial-trace program leads to \cref{purity intro,entropy intro}.
As explained around \cref{alg equals pt}, this corresponds to the result that would be obtained with $\mathcal{A}=\vN(\hat{x},\hat{p}_x)$. It depends on the boundary term $\alpha$ since the definition of $p_x$ does.

In the algebraic approach with $\mathcal{A}=\vN(\hat{x},\hat{\dot{x}})$, the velocity operator reads 
\begin{equation}
\hat{\dot{x}}=\hat{p}_x-\alpha \hat{y}\, .
\end{equation} Its commutator with $\hat{x}$ is given by $[\hat{x},\hat{\dot{x}}]=i$ so the centre of $\mathcal{A}$ is trivial. We can recognise in this case that $\hat{\dot{x}}$ is nothing but the conjugate momentum $\hat{\tilde{p}}_x$, for which $\alpha=0$. In other words, the velocity observable selects the specific conjugate momentum ${\tilde{p}}_x$, and
\begin{equation}
    \mathcal{A}=\vN(\hat{x},\hat{\dot{x}})=\vN(\hat{x},\hat{\tilde{p}}_x)\, .
\end{equation} 
According to \cref{alg equals pt}, the algebraic approach amounts to performing the partial-trace procedure using the canonical variables $(x,\tilde{p}_x,y,\tilde{p}_y)$, giving 
\begin{equation}\boxed{\gamma_{\mathcal{A}}=1\, ,\quad S_{\mathcal{A}}=0\, .} 
\end{equation}
This no longer depends on the boundary term, as expected for two uncoupled harmonic oscillators, each prepared in its vacuum state. Note however that the boundary term was not eliminated by hand; it was fixed by specifying the observables (here the position and velocity) one has access to.

\subsection{Toy model 2: linear interaction $\lambda \dot{x}y$}
\label{sec:TM2}

We now add an interaction that is linear in $\dot{x}$ and $y$ and that is controlled by a free function of time $\lambda(t)$:
\begin{equation}
    \mathcal{L}=\frac{1}{2}\left(\dot{x}^2-x^2\right)+\frac{1}{2}\left(\dot{y}^2-y^2\right)+\lambda\dot{x}y+\frac{\dd}{\dd t}(\alpha xy)\, ,
\end{equation}
still in the presence of a boundary term.
The canonical momenta are given by
$p_x=\dot{x}+(\lambda+\alpha) y$ and 
$p_y=\dot{y}+\alpha x$, for which the Hamiltonian reads
\begin{equation}
    \begin{split}
    H =& \frac{1}{2}\left(x^2+p_x^2 +y^2+ p_y^2\right) - \alpha(xp_y + yp_x)
\\ &+ \frac{\alpha^2}{2}(x^2 + y^2) - \dot{\alpha}xy\ -\lambda p_x y +\lambda\alpha y^2+\frac{1}{2}\lambda^2 y^2\, .
\end{split}
\end{equation}

\subsubsection{Partial-trace procedure or $\mathcal{A}=\vN(\hat{x},\hat{p}_x)$}

We first trace out the oscillator $y$ in these canonical variables, which amounts to the algebraic approach with $\mathcal{A}=\vN(\hat{x},\hat{p}_x)$. In \cref{apptoymodel2can1}, we compute the reduced density matrix $\hat{\rho}_x^{\text{PT}}=\hat{\rho}_{\vN(\hat{x},\hat{p}_x)}$ and show that, at second order in $\lambda$ and $\alpha$, its purity reads
\begin{equation}
\label{toy model 2 purity trace partielle}
\boxed{\begin{split}
    \gammax(t)= 1&-\frac{1}{2}\int_{t_0}^t\dd t'\int_{t_0}^t\dd t''\lambda(t')\lambda(t'')\cos[2(t'-t'')]\\
    &-\frac{\alpha(t)^2}{2}-\alpha(t)\int_{t_0}^{t} \dd t'\lambda(t')\sin[2(t-t')]\, .
\end{split}}
\end{equation}
This also gives the entropy via \cref{eq:entropy:purity:single:Gaussian:mode}.\footnote{\Cref{eq:entropy:purity:single:Gaussian:mode} applies to all one-mode Gaussian states, which have a single symplectic invariant, and for which purity and entropy thus carry the same information.\label{footnote:single:symplectic:invariant}}
Note that the boundary term enters only through its value at the time of evaluation, $\alpha(t)$, whereas the coupling contributes through its entire past history, $\lambda(t')$ for all $t'\leq t$. The reason is that the boundary term does not generate any dynamics: it only fixes which conjugate momentum $p_x$ is used at time $t$, and hence how the system is defined at that time. Since the purity depends on the definition of the system only at the time when it is evaluated, only $\alpha(t)$ matters. By contrast, $\lambda$ mediates genuine interactions, so all the entanglement built up between the system and the environment at earlier times contributes to the purity.
\vskip10pt

\subsubsection{Algebraic approach with $\mathcal{A}=\vN(\hat{x},\hat{\dot{x}})$} 

We then follow the algebraic approach using $\mathcal{A}=\vN(\hat{x},\hat{\dot{x}})$ as the algebra of accessible observables. The velocity operator is given by \cref{eq:velocity:def}, 
\begin{equation}
    \hat{\dot{x}}=\hat{p}_x-(\lambda+\alpha)\hat{y}\, .
\end{equation} 
Its commutator with the position operator is $[\hat{x},\hat{\dot{x}}]=i$ so the centre of $\mathcal{A}$ is trivial. As in \cref{sec:TM1}, the velocity coincides with a specific canonical momentum, which can be reached by performing the canonical transformation 
\begin{equation}
\label{eq:TM2:canonical:transformation}
(\hat{x}, \hat{p}_x, \hat{y} ,\hat{p} _y)\to (\hat{x},\hat{\tilde{p}}_x=\hat{p}_x-(\lambda+\alpha)\hat{y},\hat{y},\hat{\tilde{p}}_y=\hat{p}_y-(\lambda+\alpha)\hat{x})\, .
\end{equation}
One has $\dot{x}=\tilde{p}_x$, hence
\begin{equation}
    \mathcal{A}=\vN(\hat{x},\hat{\dot{x}})=\vN(\hat{x},\hat{\tilde{p}}_x)\, .
\end{equation} 
According to \cref{alg equals pt}, $\hat{\rho}_{\mathcal{A}}$ can be obtained using the partial-trace procedure performed in the set of canonical variables $(x,\tilde{p}_x,y,\tilde{p}_y)$. In terms of the latter, the Hamiltonian reads
\begin{align}
    \tilde{H}&=\frac{1}{2}(x^2+\tilde{p}_x^2+y^2+\tilde{p}_y^2)+\lambda x\tilde{p}_y +\dot{\lambda}xy+\frac{1}{2}\lambda^2 x^2\, ,
\end{align}
which no longer depends on $\alpha$. At second order in $\lambda$, in \cref{apptoymodel2can1} we show that
\begin{equation}
\label{puritytmbisalgebra}
\boxed{\begin{split}
    \gamma_{\mathcal A}(t)= & 1-\frac{1}{2}\int_{t_0}^t\dd t'\int_{t_0}^t\dd t''\lambda(t')\lambda(t'')\cos[2(t'-t'')]\\
    &-\frac{\lambda(t)^2}{2}+\lambda(t)\int_{t_0}^{t} \dd t'\lambda(t')\sin[2(t-t')]\, ,
\end{split}} 
\end{equation}
and the entropy still follows from \cref{eq:entropy:purity:single:Gaussian:mode}.
The result is independent of $\alpha$ but does not reduce to the one we would have obtained by naively setting $\alpha=0$ in \cref{toy model 2 purity trace partielle}. Instead, \cref{toy model 2 purity trace partielle} is recovered if we set $\alpha(t)=-\lambda(t)$, which is also the value for which the canonical transformation \eqref{eq:TM2:canonical:transformation} becomes trivial and $p_x=\dot{x}$. In other words, the velocity operator selects the canonical momentum corresponding to $\alpha(t)=-\lambda(t)$. 
This is consistent with the results presented in \cite{Gundhi:2024vjq}.
Setting the boundary term to zero and applying the partial-trace procedure therefore does not, in general, describe the decoherence of the observables one has access to.

\subsection{Toy model 3: non-linear interaction $\mu\dot{x}^2y$}
\label{sec:TM3}

We finally add a non-linear interaction in $\dot{x}$, controlled by the free function $\mu(t)$,
\begin{equation}
    \mathcal{L}=\frac{1}{2}\left(\dot{x}^2-x^2\right)+\frac{1}{2}\left(\dot{y}^2-y^2\right)+\mu\dot{x}^2y+\frac{\dd}{\dd t}(\alpha xy)\, ,
\end{equation}
again in the presence of a boundary term.
The canonical momenta read $p_x=\dot{x}+2\mu\dot{x}y+\alpha y$ and  $p_y=\dot{y}+\alpha x$, for which the Hamiltonian is given by
\begin{equation}
\begin{aligned}
       H =& \frac{1}{2}\left(x^2+p_x^2 +y^2+ p_y^2\right)- \alpha(xp_y + yp_x)
+ \frac{\alpha^2}{2}(x^2 + y^2)\\ & - \dot{\alpha}xy-\mu\frac{y(p_x-\alpha y)^2}{1+2\mu y}\, . 
\end{aligned}    
\end{equation}
\vskip10pt

\subsubsection{Partial-trace procedure or $\mathcal{A}=\vN(\hat{x},\hat{p}_x)$}

Tracing out the $y$ sector in the set of canonical variables $(x,p_x,y,p_y)$ gives
\begin{equation}
\label{toy model 3 purity part trace}
\boxed{  \begin{split} \gammax=&\ 1-\frac{1}{2}\int_{t_0}^t \text{d}t'\int_{t_0}^t\text{d}t''\ \mu(t')\mu(t'')\cos[3(t''-t')]\\
&-\frac{\alpha^2(t)}{2}
\end{split}}
\end{equation}
at second order in $\mu$ and $\alpha$, see \cref{apptoymodel3}.
The result depends on $\alpha$, and coincides with the algebraic approach with $\mathcal{A}=\vN(\hat{x},\hat{p}_x)$. 

Due to the non-linear interaction, the entropy no longer follows from \cref{eq:entropy:purity:single:Gaussian:mode}. However, since $\hat H_{\mathrm{int}}$ is linear in $(\hat{y},\hat{p}_y)$, at first order in the couplings the state only involves $\ket{0_y}$ and $\ket{1_y}$. The reduced state $\hat\rho_x^{\mathrm{PT}}$ therefore has a single eigenvalue of order $\mu^2$, namely $\varepsilon=(1-\gamma_x^{\rm PT})/2$, and at leading order, one finds:
\begin{equation}
    S_x^{\text{PT}}= \frac{1-\gammax}{2} \left( 1 - \ln \frac{1-\gammax}{2}\right)\,.
\end{equation}

\subsubsection{Algebraic approach with $\mathcal{A}=\vN(\hat{x},\hat{\dot{x}})$} 

The velocity operator~\eqref{eq:velocity:def} is given by 
\begin{equation}
\hat{\dot{x}}=\left(1+2\mu \hat{y}\right)^{-1} \left(\hat{p}_x-\alpha \hat{y}\right)\, ,
\end{equation}
where there is no operator-ordering ambiguity since $\hat{p}_x$ and $\hat{y}$ commute. Note that the operator $1+2\mu \hat{y}$ is invertible in the sense of being injective: if $(1+2\mu y)\psi(x,y)=0$ for every $(x,y)$, then $\psi$ vanishes everywhere except on the line $y=-1/(2\mu)$. That line has measure zero, so $\psi=0$ in $L^2(\mathbb{R}^2)$.

The commutator between the position and velocity operators is not canonical and is operator-valued:
$[\hat{x},\hat{\dot{x}}]=i(1+2\mu \hat{y})^{-1}$. Therefore, unlike in the first two models, the velocity does not reduce to a specific canonical momentum. One can nonetheless perform the canonical transformation $(x,p_x,y,p_y)\to (x,\tilde{p}_x=p_x-\alpha y, y, \tilde{p}_y=p_y-\alpha x)$, in terms of which 
\begin{equation}
\label{eq:Hamiltonian:TM3:new}
\begin{aligned}
       \tilde{H}=& \frac{1}{2}\left(x^2+\tilde{p}_x^2 +y^2+ \tilde{p}_y^2\right) -\mu\frac{y\tilde{p}_x^2}{1+2\mu y} 
\end{aligned}  
\end{equation}
and 
\begin{equation}
\hat{\dot{x}}=\left(1+2\mu \hat{y}\right)^{-1} \hat{\tilde{p}}_x\, ,
\end{equation}
following the general development of \cref{app xdot no dep on bound}.

Since $[\hat{x},\hat{\dot{x}}]=i (1+2\mu \hat{y})^{-1}$ commutes with both $\hat{x}$ and $\hat{\dot{x}}$, we get, using the Baker-Campbell-Hausdorff formula:
\begin{align}
e^{i\eta\hat{x}}e^{i\xi\hat{\dot{x}}}e^{-i\eta\hat{x}}e^{-i\xi\hat{\dot{x}}}&=e^{-\eta\xi[\hat{x},\hat{\dot{x}}]}\nonumber \\
&=\exp\left[-i\eta\xi(1+2\mu\hat y)^{-1}\right]\, . \end{align}
This implies that $\exp[-i\sigma(1+2\mu\hat y)^{-1}]\in\mathcal{A}$ for all $\sigma\in\mathbb{R}$, namely $(1+2\mu \hat{y})^{-1}$ is affiliated with $\mathcal{A}$.  It follows that $\hat{y}$, and hence $\hat{\tilde{p}}_x=\hat{\dot{x}}(1+2\mu\hat{y})$, are also affiliated with $\mathcal{A}$. 
The algebra can be thus written as
\begin{equation}
\mathcal{A}=\vN(\hat{x},\hat{\tilde{p}}_x,\hat{y})\ .
\end{equation}
The Hamiltonian \eqref{eq:Hamiltonian:TM3:new} expressed in terms of $\hat x$, $\hat{\tilde p}_x$ and $\hat y$, does not depend on $\alpha$, and neither does the initial state since $\alpha(t_0)=0$, see \cref{footnote:alpha:0}. Hence all expectation values of operators in $\mathcal A=\mathrm{vN}(\hat x,\hat{\tilde p}_x,\hat y)$, and therefore the algebraic reduced state, are independent of the boundary term. This proves that the result of the algebraic approach is independent of the boundary term. Below, a perturbative expansion in $\mu$ will have to be performed, but the above argument is non-perturbative. 
\vskip10pt

\paragraph{Central decomposition} $ $\\

Since the velocity does not reduce to a specific canonical momentum, the algebraic approach cannot be implemented by a mere partial-trace calculation and the procedure outlined in \cref{sec:Algebraic_Decoh:Finite_Dim} has to be followed.

The centre of $\mathcal{A}$ is generated by $\hat{y}$,
\begin{equation}
    \mathcal{Z}(\mathcal{A})=\vN(\hat{y})\, .
\end{equation}
The projectors belonging to the centre are the operators of the form $
\int_I \dd y\ket{y}\bra{y}$, 
where $I$ is a Borel set. However, one cannot use them to construct a basis of $\mathcal{Z}(\mathcal{A})$. Indeed, consider a family $(\int_{I_k} \dd y\ket{y}\bra{y})_k$ of such operators. The sets $I_k$ must be disjoint to ensure the orthogonality of the basis. 
But then, the family cannot distinguish between two eigenvalues of $\hat{y}$ lying within the same set, which prevents it from forming the expected basis.

To implement the algebraic approach nevertheless, let us discretise the spectrum of $\hat{y}$ into the countable family $(y_i\equiv i\Delta y)_{i\in\mathbb{Z}}$ with lattice spacing $\Delta y$. 
In this setting, we have
\begin{equation}
    \hat{y }=\sum_i y_i\hat{P}_i
\end{equation}
where $\hat{P}_i\equiv\hat{1}_{\mathcal{H}_x}\otimes\ket{i}\bra{i}$ with $\langle i|j\rangle=\delta_{ij}$. Introducing the ket $\ket{y_i}=\frac{1}{\sqrt{\Delta y}}\ket{i}$, the continuous limit is obtained for $\Delta y\to0$, where $\langle y_i|y_j\rangle=\delta_{ij}/\Delta y\to\delta(y_i-y_j)$, so that $1/\Delta y$ plays the role of $\delta(0)$. 
The projectors $\hat{P}_i$ span the centre:
\begin{align}
    \mathcal{Z}(\mathcal{A})=\text{span}(\hat{P}_i,\ i\in\mathbb{Z})\, .
\end{align}
In the decomposition~\eqref{eq:A:decomp:Proj}, $\hat{P}_i  \hat{A} \hat{P}_i$ may be viewed as acting on the eigenspace $\mathcal{H}_i=\mathcal{H}_x \otimes \mathbb{C}\ket{i}$ associated to the eigenvalue $y_i$.
The central decomposition~\eqref{central decompo} thus reads
\begin{equation}
\label{eq:TM3:central:decomp}
\begin{cases}
\mathcal{H}\simeq \oplus_i  \mathcal{H}_i\,  \\ 
    \mathcal{A}\simeq \oplus_i  \mathcal{A}_i
\end{cases}
\end{equation}
where 
\begin{equation} 
\mathcal{A}_i=\hat{P}_i\mathcal{A}\hat{P}_i\subset\mathcal{B}(\mathcal{H}_x\otimes
    \mathbb{C}\ket{i})
 \end{equation}
has trivial centre.
\vskip10pt

\paragraph{Generalised bipartite decomposition} $ $\\

Any element $\hat{A}$ of $\mathcal{A}$ may be written as   $\hat{A}=f(\hat{x},\hat{p}_x,\hat{y})$, hence, one can write 
\begin{align}   \hat{P}_i\hat{A}\hat{P}_i=\hat{P}_if(\hat{x},\hat{p}_x,\hat{y})\hat{P}_i&=f(\hat{x},\hat{p}_x,y_i)\hat{P}_i \nonumber \\
&\equiv \hat{A}(y_i)\otimes\ket{i} \bra{i}\, .
\end{align}
The function $f$ being an arbitrary bounded function, when $\hat{A}$ ranges over $\mathcal{A}$, $(\hat{A}(y_i))_i$ describes the whole set $\mathcal{B}(\mathcal{H}_x)^{\mathbb{Z}}$. 
Moreover, $\ket{i}\bra{i}$ is just the identity on $\mathbb{C}\ket{i}$.
This is why each factor $\mathcal{A}_{i}$ can be further decomposed into $\mathcal{A}_i\simeq\mathcal{B}(\mathcal{H}_x)\otimes \hat{1}_{\mathbb{C}\ket{i}}$, which inserted in the central decomposition~\eqref{eq:TM3:central:decomp} leads to
\begin{equation}
\begin{aligned}
\begin{cases}
\mathcal{H}\simeq \oplus_i  (\mathcal{H}_x\otimes \mathbb{C}\ket{i}) \\ 
      \mathcal{A}\simeq \oplus_i [\mathcal{B}(\mathcal{H}_x)\otimes \hat{1}_{\mathbb{C}\ket{i}}]
\end{cases}\, .
\end{aligned}
\end{equation}
In the spirit of the 
algebraic approach outlined in 
\cref{sec:Algebraic_Decoh:Finite_Dim}, we simply disregard the sectors $\mathbb{C}\ket{i}$, which we consider as environment sectors (see \cref{footnote:env:sys}), so that the reduced Hilbert space is given by a direct sum of copies of $\mathcal{H}_x$ labelled by $i\in\mathbb{Z}$:
\begin{equation}
\mathcal{H}_{\mathcal{A}}=\bigoplus_i\mathcal{H}_x\, ,
\end{equation}
on which the algebra $\mathcal{A}$ can be realised as the block-diagonal operators
\begin{align}
    \mathcal{A}\simeq\bigoplus_i \mathcal{B}(\mathcal{H}_x) \subset \mathcal{B}(\mathcal{H}_{\mathcal{A}})\, .
\end{align}
This correspondence can be made explicit at the level of the operators $\hat{A}\in\mathcal{A}$ by
\begin{align}
    \hat{A}=\sum_i \hat{A}(y_i)\otimes \ket{i}\bra{i} \longleftrightarrow\bigoplus_{i}  \hat{A}(y_i)\, ,
\end{align}
and the trace on the Hilbert space $\mathcal{H}_{\mathcal{A}}$  reads 
\begin{equation}  
\label{eq:traceHA}
\mathrm{Tr}_{\mathcal{H}_{\mathcal{A}}}\left[\bigoplus_i  \hat{A}(y_i)\right]=\sum_i  \mathrm{Tr}_{\mathcal{H}_x}\left[\hat{A}(y_i)\right]\, .
\end{equation}
\vskip10pt

\paragraph{Reduced state and its decoherence indicators} $ $\\

Following \cref{rhoA formule} in finite dimensions, the reduced density matrix reads
\begin{equation}
\hat{\rho}_{\mathcal{A}}=\bigoplus_i\mathrm{Tr}_{\mathbb{C}\ket{i}}(\hat{P}_i\hat{\rho}\hat{P}_i)\, ,
\end{equation}
where $\mathrm{Tr}_{\mathbb{C}\ket{i}}(\cdot)\equiv\bra{i}\cdot\ket{i}$. 
 Moreover,
\begin{align}
   \mathrm{Tr}_{\mathbb{C}\ket{i}}(\hat{P}_i\hat{\rho} \hat{P}_i)=&\int \dd x\dd x' \langle i|i\rangle\bra{x,i}\hat{\rho}\ket{x',i}\langle i|i\rangle \ket{x}\bra{x'}\nonumber\\
    =&\int \dd x\dd x'\bra{x,i}\hat{\rho}\ket{x',i} \ket{x}\bra{x'}\, ,
\end{align}
hence
\begin{align}
\hat{\rho}_{\mathcal{A}}=\bigoplus_i \int \dd x\dd x'\ \bra{x,i}\hat{\rho}\ket{x',i} \ket{x}\bra{x'}\, .
\end{align}
This can be rewritten as
\begin{equation}
\boxed{\hat{\rho}_{\mathcal{A}}=\bigoplus_i \, p_i\,\hat{\rho}_{\mathcal{A}_i}\, ,}
\label{eq:TM3:rhoA}
\end{equation}
    where
\begin{equation}
\label{eq:TM3:p(y):def}
    p_i=\mathrm{Tr}_{\mathcal{H}}(\hat{\rho} \hat{P}_i)=\int \dd x \bra{x,i}\hat{\rho}\ket{x,i}\ 
\end{equation}
is the probability that a measurement of $\hat{y}$ in the state $\hat{\rho}$ returns $y_i$,  and 
\begin{equation}
\label{eq:TM3:rhoAy:def}
      \hat{\rho}_{\mathcal{A}_i}=\frac{1}{p_i}\int \dd x\dd x'\bra{x,i}\hat{\rho}\ket{x',i}\ket{x}\bra{x'} 
\end{equation}
is the reduced density matrix conditioned on this outcome.
\vskip10pt

The purity of $\hat{\rho}_{\mathcal{A}}$ is thus given by
\begin{align}
\label{eq:purity:decomposition}
\boxed{\gamma_{\mathcal{A}}=\mathrm{Tr}_{\mathcal{H}_{\mathcal{A}}}(\hat{\rho}_{\mathcal{A}}^2)
    =\sum_i \ p_i^2\gamma_{\mathcal{A}_i}\, ,}
\end{align}
where $\gamma_{\mathcal{A}_i}\equiv \mathrm{Tr}_{\mathcal{H}_{x}}(\hat{\rho}_{\mathcal{A}_i}^2)$ is the purity of $\hat{\rho}_{\mathcal{A}_i}$, and the von-Neumann entropy by
\begin{align}
\label{eq:TM3:SvN:decomposition}
\boxed{     S_{\mathcal{A}}= S_{\mathrm{vN}}[p]+ \sum_i p_iS_{\mathrm{vN}}[\hat{\rho}_{\mathcal{A}_i}]\, .}
\end{align}
\vskip10pt

\paratitle{Continuous limit.}~In the continuous limit $\Delta y\to 0$, the ket $\ket{i}$ can be identified with the usual ket $\ket{y}$ via $
\ket{i}\sim\sqrt{\Delta y}\ket{y}$.
The probability $p_i$ becomes
\begin{align}
    p_i&\sim\Delta y \int \dd x \bra{x,y}\hat{\rho}\ket{x,y} \equiv \Delta y \, p(y)\, , 
    \end{align}
where $p(y)$ is the probability density that a measurement of $\hat{y}$ in the state $\hat{\rho}$ returns $y$. The reduced density matrices $\hat{\rho}_{\mathcal{A}_i}$ thus converges to a continuous family of reduced density matrices labelled by $y\in\mathbb{R}$:
\begin{align}
\hat{\rho}_{\mathcal{A}_i}&\to\frac{1}{p(y)}\int \dd x\dd x'\bra{x,y}\hat{\rho}\ket{x',y}\ket{x}\bra{x'}\equiv \hat{\rho}_{\mathcal{A}_y}\, .
\end{align}
In this limit, we are thus left with a classical distribution $p(y)$ of conditioned reduced density matrices $\hat{\rho}_{\mathcal{A}_y}$.
 The purity is then given by the continuous version of \cref{eq:purity:decomposition},
\begin{align}
    \gamma_{\mathcal{A}}=\Delta y\sum_i\Delta y\, p^2(y_i)\gamma_{\mathcal{A}_i}
    \to\frac{1}{\delta(0)}\int \dd y \, p^2(y)\gamma_{\mathcal{A}_y}\, ,
\label{eq:purity:p(y):gen}
\end{align}
and the von-Neumann entropy by the continuous version of \cref{eq:SvN:decomposition},
\begin{equation}
\label{eq:vN:p(y):gen}
S_{\mathcal{A}}\to-\int\mathrm{d}y\, p(y)\ln\left[\frac{p(y)}{\delta(0)}\right]+\int\mathrm{d}y\, p(y)\, S_{\mathrm{vN}}[\hat{\rho}_{\mathcal{A}_y}]\, .
\end{equation}
The first term is the differential entropy of $p(y)$ shifted by the infinite constant $\ln\delta(0)$. Note that, if $\hat{\rho}_{\mathcal{A}_y}$ have finite entropy and purity, then $\gamma_{\mathcal{A}}=0$ and $S_{\mathcal{A}}=\infty$ if $p(y)$ is a smooth distribution, because of the diverging volume factors $\delta(0)$. The reason is that, in the continuous limit, a pure state is such that $p(y)=\delta(y-y_0)$ is a Dirac distribution and $\hat{\rho}_{\mathcal{A}_{y_0}}$ is a pure state (one can check that \cref{eq:purity:p(y):gen,eq:vN:p(y):gen} give $\gamma_{\mathcal{A}}=1$ and $S_{\mathcal{A}}=0$ in that case). Any smooth function $p(y)$ contains infinitely less information than a Dirac distribution, which explains the divergence. In other words, the state is infinitely mixed over the continuum $y\in\mathbb{R}$ for any probability density $p(y)$ that contains no atoms.
\vskip10pt

\paratitle{Centre resolution and regulated parameters.}~In practice however, the algebra centre is necessarily measured with finite resolution. If $\Delta y$ denotes that resolution, 
we recover \cref{eq:purity:decomposition} and \cref{eq:TM3:SvN:decomposition} where the divergence is regulated. When $\Delta y$ is sufficiently small, typically when $ \Delta y\ll \sigma_y$ with $\sigma_y$ the standard deviation of the density of probability $p(y)$, both equations can be approximated by 
\begin{align}\gamma_{\mathcal{A}}(t)\simeq\Delta y\int \dd y p^2(y) \gamma_{\mathcal{A}_y}\label{eq:pur:lim:cont:TM3}
\end{align}
and 
\begin{align}
   S_{\mathcal{A}}(t)\simeq-\ln\Delta y - \int \dd y p(y) \ln p(y)+\int \dd y \, p(y)S_{\text{vN}}[\hat{\rho}_{\mathcal{A}_y}] \, .\label{eq:ent:lim:cont:TM3}
\end{align}
This amounts to replacing $\delta(0)$ by $1/\Delta y$ in \cref{eq:purity:p(y):gen,eq:vN:p(y):gen}.
Purity and entropy now take finite values that depend on the resolution on the centre.
In what follows, in order to characterize the reduced state independently of the resolution $\Delta y$, we adopt the following strategy. For the purity, we compare it with its value at some reference time
$t_{\mathrm{ref}}$  \begin{align}
    \boxed{R_{\mathcal{A}}(t)\equiv \frac{\gamma_{\mathcal{A}}(t)}{\gamma_{\mathcal{A}}( t_\mathrm{ref})}\,.}
\end{align}
This ratio captures the deviation from the initial purity, it is finite and independent of the regulator $\Delta y$. Note however that it is not necessarily smaller than unity, unless the configuration at $t_\mathrm{ref}$ is pure. The von-Neumann entropy is easier to handle, since the first term in \cref{eq:vN:p(y):gen} is nothing but the \emph{differential entropy}~\cite{Cover:2005lom} of $p(y)$ shifted by the infinite constant $\ln\delta(0)$. It is thus straightforward to remove the divergent part by subtracting the entropy at the reference time $t_\mathrm{ref}$,
\begin{equation}
\boxed{
    \Delta S_{\mathcal{A}}(t) \equiv S_{\mathcal{A}}(t) - S_{\mathcal{A}}(t_\mathrm{ref})\, ,}
\end{equation}
which is again finite and independent of the regulator $\Delta y$.
\vskip10pt

\paratitle{Computation of $\hat{\rho}_{\mathcal{A}_y}$ and $p(y)$.}~The initial state being globally pure, $\hat{\rho}(t)$ remains pure since it undergoes unitary evolution. Denoting $\hat{\rho}(t)=\ket{\Omega(t)}\bra{\Omega(t)}$, \cref{eq:TM3:rhoAy:def} then leads to
\begin{align}
     \hat{\rho}_{\mathcal{A}_y}(t)
     &=\ket{\phi_y(t)}\bra{\phi_y(t)}
\end{align}
where
\begin{equation}
\ket{\phi_y(t)}=\frac{1}{\sqrt{p(y)}}\int \dd x\langle x,y\ket{\Omega(t)}\ket{x}\, .
\end{equation} 
This is why $\hat{\rho}_{\mathcal{A}_y}$ is also pure, $\gamma_{\mathcal{A}_y}=1$, and the mixedness of $\hat{\rho}_{\mathcal{A}}$ comes only from the classical uncertainty $p(y)$ about the value of $y$:
\begin{align}
\label{eq:purity:norm:TM3}
R_{\mathcal{A}}(t)=&\frac{\displaystyle\int \dd y\, p^2(y,t)}{\displaystyle\int \dd y\, p^2(y, t_\mathrm{ref})}\, ,\\
    \Delta S_{\mathcal{A}}(t)=&-\int\dd y \left[p(y,t)\ln p(y,t)- p(y,t_\mathrm{ref})\ln p(y,t_\mathrm{ref})\right]\, .
\label{eq:entropy:shifted:TM3}
\end{align}

Only the distribution $p(y)$ remains to be computed. Using an integral representation of the projector $\hat{P}_y$,
\begin{align}    \hat{P}_y=\hat{1}_x\otimes\ket{y}\bra{y}=\frac{1}{2\pi}\int_{-\infty}^{+\infty}\dd \xi e^{i\xi(\hat{y}-y)}\, ,
\end{align}
\cref{eq:TM3:p(y):def} leads to
\begin{align}
    p(y)
    &=\frac{1}{2\pi}\int_{-\infty}^{+\infty}\dd \xi\ \bra{\Omega} e^{i\xi(\hat{y}-y)}\ket{\Omega}\\
    & = \int \dd x \left\vert\psi(x,y;t)\right\vert^2
\end{align}
where $\psi(x,y;t)=\langle x,y\vert\Omega(t)\rangle$ is the wavefunction that describes the state $\ket{\Omega}$. In \cref{app:TM3:p(y)}, we show how the above can be computed in the in-in formalism. Let us note that, although $\gamma_{\mathcal{A}_y}$ and $S_{\mathrm{vN}}[\hat{\rho}_{\mathcal{A}_y}]$ generically start at second order in the interaction Hamiltonian $H_{\text{int}}$, $p(y)$ generically starts at first order in $H_{\text{int}}$ since $p(y)=\langle \delta(\hat{y}-y)\rangle$ is linear in the state $\hat{\rho}$. 
This is why the interaction Hamiltonian~\eqref{eq:Hamiltonian:TM3:new} has to be expanded to second order in $\mu$, and this leads to
   \begin{equation}
   \label{eq:p(y):TM3:pert}
    p(y)=\frac{e^{-y^2}}{\sqrt{\pi}}\left[1-y I_1(t) +\frac{1}{2}(1-2y^2)I_2(t)+\mathcal{O}(\mu^3)\right]
\end{equation}
with 
\begin{align}
        I_1(t)&=\int^{t}_{t_0}\dd t_1 \mu(t_1)\sin(t_1-t)\, ,
         \label{eq:I1:TM3}\\
        \begin{split}
         I_2(t)&=\int_{t_0}^t\dd t_1\int_{t_0}^{t_1}\dd t_2\mu(t_1)\mu(t_2)\sin(t_1-t)\\ &\times[\sin(t-t_2)+2\sin(2t_1+t-3t_2)]\\ &\, +2\int_{t_0}^{t}\dd t_1\mu^2(t_1)\sin[2(t-t_1)]\ .
         \end{split}
         \label{eq:I2:TM3}
\end{align}

These expressions make it clear why corrections to the purity and entropy start at order $\mu^2$. Indeed, denoting $p_{\mathrm{G}}(y)=e^{-y^2}/\sqrt{\pi}$ the zeroth-order distribution, at first order \cref{eq:p(y):TM3:pert} gives $p(y) = p_{\mathrm{G}}(y) (1-y I_1) = p_{\mathrm{G}}(y) + p_{\mathrm{G}}'(y)I_1/2 = p_{\mathrm{G}}(y+ I_1/2) $. At that order $p(y)$ remains a normalised Gaussian, only its mean is shifted but that leaves the integrals in \cref{eq:purity:norm:TM3,eq:entropy:shifted:TM3} unchanged. 
\vskip10pt

\paratitle{Results for $R_{\mathcal{A}}$ and $\Delta S_{\mathcal{A}}$.}~At second order, with $t_{\mathrm{ref}}=t_0$, one finds
\begin{equation}
   \boxed{\begin{aligned}
R_{\mathcal{A}}(t)= &1+\frac{1}{4}\left[I_1^2(t)+2 I_2(t)\right],   \\
\Delta S_{\mathcal{A}}(t) =& -\frac{1}{4}\left[I_1^2(t)+2 I_2(t)\right] .
    \end{aligned}}
    \label{eq:RA:SA:TM3}
\end{equation}
A few comments are in order. First, the result is independent of $\alpha$, as expected. Second, $\Delta S_{\mathcal{A}}=1-R_{\mathcal{A}}$, hence the purity and the von-Neumann entropy carry the same information. This was also the case for the Gaussian states obtained with linear interactions in \cref{sec:TM2}, since those have a single symplectic invariant, see \cref{footnote:single:symplectic:invariant}. This time, the states $\hat{\rho}_{\mathcal{A}_y}$ are not Gaussian, but they are pure, and $p(y)$ \emph{is} a Gaussian distribution at order $\mu^2$, with mean $\bar{y}=-I_1/2$ and variance $\sigma_y^2=1/2-(I_1^2+2I_2)/4$. We already explained why the mean drops out of integrals that do not depend on $y$ explicitly, hence $\Delta S_{\mathcal{A}}$ and $R_{\mathcal{A}}$ can only be given by the combination $I_1^2+2I_2$ (at order $\mu^3$ and higher, the situation is different). Third, as for the linear-interaction purity~\eqref{toy model 2 purity trace partielle}, the coupling $\mu(t)$ enters the result through time-integrated contributions. 

\begin{figure}
  \centering
  \includegraphics[width=\columnwidth]{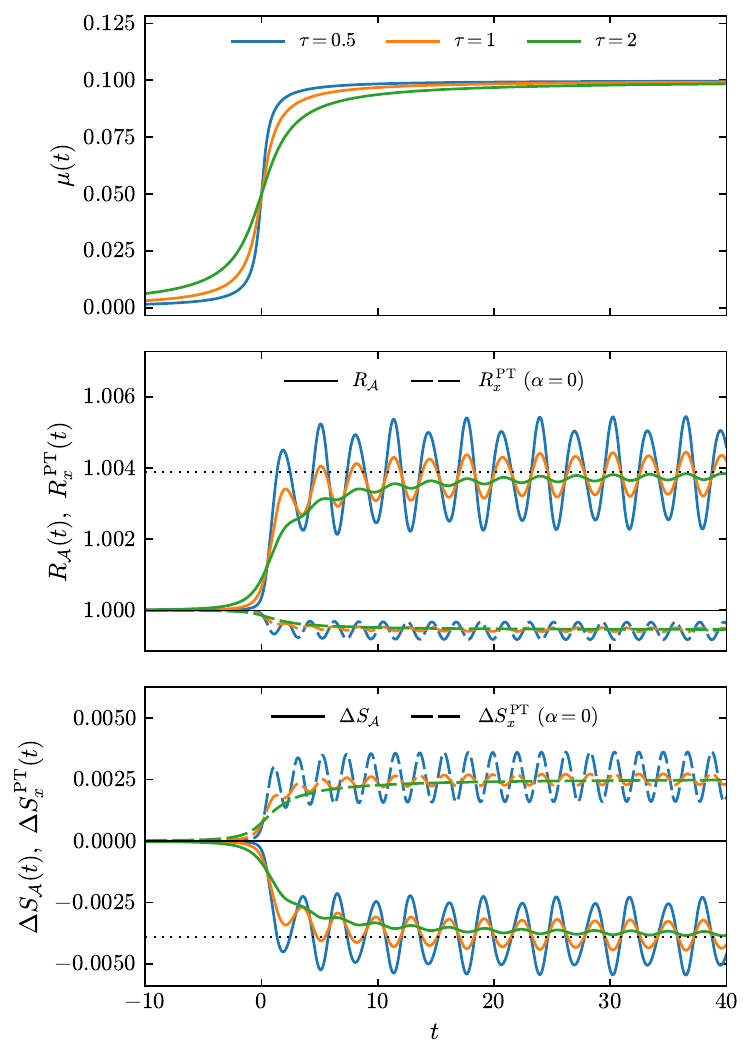}
  \caption{Coupling constant $\mu(t)$, ratios $R_{\mathcal{A}}(t)$, $R_x^{\text{PT}}(t)$, and entropies $\Delta S_{\mathcal{A}}$, $\Delta S_x^{\text{PT}}$ as a function of time $t$ with $\mu_0=0.1$ and $t_0=-1000$. The dotted line indicates the asymptotic mean values of the plotted quantities. }
  \label{fig:RA}
\end{figure}

For concreteness, let us consider the case where the interaction is turned on smoothly around the time $t=0$ according to
\begin{equation}
\mu(t)=\mu_0\left[\frac{1}{2}+ \frac{1}{\pi}\arctan\left(\frac{t}{\tau}\right)\right] .
\end{equation}
Here, $t_0\to -\infty$ and the timescale $\tau$ controls the rate at which the coupling is turned on towards the asymptotic value $\mu_0$. Taking $t_{\mathrm{ref}}=t_{0}$, this provides numerical results for the ratios $R_{\mathcal{A}}(t)$ and $R_x^{\text{PT}}(t)\equiv {\gammax(t)}/{\gammax(t_0)}$ and for the entropies $\Delta S_{\mathcal{A}}$ and $\Delta S_x^{\text{PT}}\equiv S_{\text{vN}}[\hat{\rho}_x^{\text{PT}}(t)]-S_{\text{vN}}[\hat{\rho}_x^{\text{PT}}(t_0)]$ that are displayed in \cref{fig:RA}. 
Our ``decoherence'' indicators exhibit oscillations whose amplitude decreases with $\tau$, causing them to vanish in the adiabatic limit. These oscillations are superimposed on an underlying increase of the purity ratio and decrease of the differential entropy. The results obtained from the partial trace display similar oscillations, but with opposite underlying trends.
We emphasise, however, that within the algebraic approach, these indicators characterise only the classical probability density $p(y)$. They therefore do not capture genuine ``decoherence'' or ``recoherence''~\cite{Kranas:2025jgm} in the quantum-mechanical sense, but rather the broadening or narrowing of the probability distribution.

Coming back to purity, one can distinguish two contributions:
\begin{align}
\gamma_{\mathcal{A}}(t)\simeq\gamma_{\mathcal{A}}(t_0=-\infty)R_{\mathcal{A}} (t)=\frac{\Delta y}{\sqrt{2\pi}}R_{\mathcal{A}}(t)\, .
\label{eq:gammaA:disc:cont}
\end{align}
When $t\to -\infty$, $\gamma_{\mathcal{A}}(t)\to\frac{\Delta y}{\sqrt{2\pi}}<1$, implying that the reduced state is already mixed before any dynamics has taken place. 
This is because, when the interaction is switched on, the structure of the algebra of observables $\mathcal{A}$ changes abruptly, even if the whole quantum state is not yet affected.
In addition to this  ``structural'' or ``kinematic'' effect, the dynamics then induces a gradual deviation of the purity from its initial value, which is described by $R_{\mathcal{A}}(t)$ and which can exceed unity.
Note that the structural effect is not modified by interaction terms $f(x,y,t)$ that couple the configuration variables $x$ and $y$, since those leave the definition of the velocity operator $\hat{\dot{x}}$ unchanged and thus do not modify the algebra $\mathcal{A}$.
They however contribute to the dynamics and leave an imprint on $R_{\mathcal{A}}(t)$.

\section{Conclusion}
\label{sec:conclusion}

In this work, we have shown how the decoherence program can be formulated when the system cannot be identified with a tensor factor of the Hilbert space, but with the algebra $\mathcal{A}$ generated by the observables one has access to. The reduced state is then obtained from the central decomposition of $\mathcal{A}$: it describes a classical distribution over superselection sectors, within each of which a standard system--environment bipartition is recovered. Accordingly, the purity and the von Neumann entropy split into a classical contribution, coming from the uncertainty about the value of the observables generating the centre, and a quantum contribution, given by the mixedness of the states conditioned on these values, see \cref{eq:purity:finite:dimension,eq:SvN:decomposition,eq:purity:decomposition,eq:TM3:SvN:decomposition}. When $\mathcal{A}$ is the set of operators acting on a tensor factor, the centre is trivial and the standard partial-trace program is recovered.

We have applied this program to systems where the partial-trace approach is ambiguous. For two coupled harmonic oscillators, defining the system through its position and velocity, $\mathcal{A}=\vN(\hat{x},\hat{\dot{x}})$, rather than through a choice of canonical momentum, yields results that are independent of boundary terms, non-perturbatively. When the interaction is linear in the velocity, the velocity coincides with a specific canonical momentum, and the algebraic approach reduces to the partial-trace program for that particular choice, which is therefore no longer arbitrary.
When the interaction is non-linear in the velocity, however, $[\hat{x},\hat{\dot{x}}]$ depends on the environment variable $\hat{y}$, which thus enters the algebra and generates its centre. The system then contains a classical component, whose distribution $p(y)$ is responsible for all the mixedness of the reduced state, since the conditioned states remain pure.

This illustrates a general feature of the algebraic approach: specifying which observables are accessible may force some environment degrees of freedom to be included in the system, as classical variables. This leads to two main differences with respect to the partial-trace approach. First, the purity may be singular at vanishing coupling, since the algebra itself changes discontinuously when interactions are switched on. Second, when the centre has a continuous spectrum, the purity vanishes and the entropy diverges, unless the centre is resolved with a finite resolution $\Delta y$. Quantities that do not depend on the value of $\Delta y$, such as the purity ratio $R_{\mathcal{A}}$ and the differential entropy $\Delta S_{\mathcal{A}}$, then capture the dynamics of decoherence. $R_{\mathcal A}$ can exceed one and $\Delta S_{\mathcal A}$ can be negative, since the distribution $p(y)$ can become more peaked under the effect of the interaction, and their interpretation in terms of ``loss of quantum coherence'' therefore no longer holds.
\vskip10pt

Several directions remain to be explored. First, the role of the resolution $\Delta y$ could be made more precise, for instance by modelling the finite precision with which the generators of the centre are measured. If the centre is resolved with uniform accuracy in $y$, then $\Delta y$ is constant and $\dd y$ is the appropriate measure in the integrals of \cref{sec:TM3}. If, instead, the accuracy is uniform in some other function $f(y)$ of the centre generator, the measure $\dd f$ should be used. For instance, if the accuracy is uniform in $-i[\hat{x},\hat{\dot{x}}]$, then $f(y)=(1+2\mu y)^{-1}$, and one finds $R_\mathcal{A}(t) \to \frac{\mu(t_\mathrm{ref})}{\mu(t)}\left[R_{\mathcal{A}}(t) + \mu^2(t) - \mu^2(t_\mathrm{ref}) - 2\mu(t) I_1(t)\right]$. In other words, $R_\mathcal{A}$ and $\Delta S_{\mathcal{A}}$ depend on the choice of paramaterization of the centre. Reparametrisations $y\to f(y)$ leave the central decomposition unchanged but modify the integration measure in the continuous limit. This simply reflects the fact that the amount of decoherence experienced by an observer depends on how they resolve the centre. Therefore, $R_\mathcal{A}$ and $S_\mathcal{A}$ only make sense once we specify, in addition to the algebra $\mathcal{A}$, the  empirical procedure through which we have access to its operators, and, in particular which operators are measured and with what accuracy.

In more formal terms, the above argument follows from the fact that, in the continuous limit, the algebra is the direct integral
\begin{equation}    \mathcal{A}\simeq\int_{\mathbb R}^{\oplus}\dd y \,\mathcal{B}(\mathcal{H}_x)
\simeq\mathcal B(\mathcal {H}_x)\otimes L^\infty(\mathbb R)\, ,
\end{equation}
which does not have minimal projectors on which to normalise the trace.
Instead, the algebra admits a family of faithful normal semi-finite traces labelled by a positive function $g$,
\begin{equation}
    \tau_g(\hat{A})=\int \dd y\, g(y) \mathrm{Tr}_{\mathcal H_x}\hat A(y)
\end{equation}
with respect to which the classical distribution of the conditioned reduced states is $p(y)/g(y)$. Each choice of $g$ corresponds to a choice of parametrisation: $g(y)=|f'(y)|$. 

One may also prefer to work with indicators that are invariant under centre reparametrizations, and consider quantum information measures that are homogeneous
of degree one in the reduced states. 
These usually involve a reference state, to which the state under consideration is compared, see for instance the Petz–R\'enyi entropies~\cite{Kudler_Flam_2023}.

Second, the algebra generated by the position at different times may be larger than $\vN(\hat{x},\hat{\dot{x}})$ in interacting theories, since higher time derivatives may bring in new operators. For instance, consider the case where the two oscillators are coupled through their positions: $\hat{H}=(\hat{x}^2+\hat{p}_x^2 + \hat{y}^2+\hat{p}_y^2 )/2 + g \hat{x} \hat{y}$. Successive time derivatives of $\hat{x}$ give $\dot{\hat{x}}=\hat{p}_x$, $\ddot{\hat{x}}=-\hat{x}-g\hat{y}$ and $\dddot{\hat{x}}=-\hat{p}_x-g \hat{p}_y$. With the velocity only, $\mathrm{alg}(\hat{x},\hat{\dot{x}})=\mathrm{alg}(\hat{x},\hat{p}_x)$ is a tensor factor and one recovers the partial-trace result, as is generally the case for interactions that do not involve velocities. However, by adding the second and third time derivatives one obtains the full algebra. Physically, a complete record of $x(t)$ allows one to reconstruct $y$ from its effect on the dynamics of $x$ (in control theory, this property is called observability~\cite{Hermann:1977})\footnote{The same mechanism operates in the qubit model of \cref{sec:coupled:qubits}, for which $\hat{\ddot X}_1=i[\hat H,\hat{\dot X}_1]=-(\omega_1^2+\Omega^2)\hat X_1-2\omega_1\Omega\,\hat X_1\hat Z_2-\omega_2\Omega\,\hat Z_1\hat X_2 $. The last term does not commute with $\hat Z_2$, so it lies outside $\mathrm{alg}(\hat X_1,\hat{\dot X}_1)$ whenever $\omega_2\Omega\neq0$. Multiplying by $\hat Z_1$ gives $\hat X_2$. Together with $\hat Z_2$, this generates all of $\mathcal B(\mathcal H_2)$, so measuring $\hat X_1$ at all times again gives access to the whole system.} and leave no room for decoherence at all. In such cases, the accessible algebra may depend on the time resolution of the measurements, since higher derivatives require a finer time resolution. This shows again that the decoherence experienced by an observer is contingent on the details of their measurement protocol. 

Finally, extending the program to quantum fields, where local algebras are of type~III, and to gauge theories, where the centre is related to edge modes, would connect it to the other situations listed in \cref{sec:intro:failures}.
\vskip10pt

\textbf{Acknowledgements.}~We thank Xiangyu Cao for insightful discussions.

\begin{widetext}

\appendix
\crefalias{section}{appendix}

\section{Reduced density matrix in the algebraic approach}
\label{demo rhoA}

We first show the uniqueness of the solution $\hat{\rho}_\mathcal{A}$ to \cref{eq:Tr:cond}. Assuming $\mathrm{Tr}_{\mathcal{H}}(\hat{1}_{\mathcal{A}}\hat{\rho}) \neq 0$, suppose that $\hat{\rho}_1, \hat{\rho}_2 \in \mathcal{A}$ both satisfy \cref{eq:Tr:cond}. Their difference $\hat{D} = \hat{\rho}_1 - \hat{\rho}_2$ is a Hermitian operator that lies in $\mathcal{A}$ and satisfies
\begin{equation}
\mathrm{Tr}_{\mathcal{H}_{\mathcal{A}}}(\hat{D}\hat{A}) = 0 \, , \quad \forall \hat{A}\in\mathcal{A}\, .
\end{equation}
Since $\hat{D}\in\mathcal{A}$, one can take $\hat{A} = \hat{D}$, which gives $\mathrm{Tr}_{\mathcal{H}_{\mathcal{A}}}(\hat{D}^2) = \mathrm{Tr}_{\mathcal{H}_{\mathcal{A}}}(\hat{D}^\dagger\hat{D}) = 0$. If we denote by $d_i\in\mathbb{R}$ the eigenvalues of $\hat{D}$, this reads $\sum_i d_i^2=0$, hence $d_i=0$ for all $i$ and $\hat{D}=0$.
\vskip10pt
We now show that $\hat{\rho}_\mathcal{A}$ exists and derive its explicit expression. Consider an arbitrary operator $\oplus_{i=1}^N\left(\hat{A}_{\mathcal{A}_i}\otimes \hat{1}_{\mathcal{E}_i}\right)\oplus0_{d_0 }$ in $\mathcal{A}$. Its expectation value in the state $\hat{\rho}$ reads
\begin{align} 
\mathrm{Tr}_{\mathcal{H}}\left\{\hat{\rho} \left[\bigoplus_{i=1}^N\left(\hat{A}_{\mathcal{A}_i}\otimes \hat{1}_{\mathcal{E}_i}\right)\oplus0_{d_0 }\right]\right\}&=
\sum_{i=1}^N \mathrm{Tr}_{\mathcal{H}}\left\{\hat{\rho} \left[0_{\mathcal{H}_1}\oplus\ldots\oplus(\hat{A}_{\mathcal{A}_i}\otimes\hat{1}_{\mathcal{E}_i})\oplus\ldots\oplus0_{\mathcal{H}_N}\oplus0_{d_0}\right]\right\} \\
&=\sum_{i=1}^N \mathrm{Tr}_{\mathcal{H}}\left\{\hat{\rho} \hat{P}_i\left[0_{\mathcal{H}_1}\oplus\ldots\oplus(\hat{A}_{\mathcal{A}_i}\otimes\hat{1}_{\mathcal{E}_i})\oplus\ldots\oplus0_{\mathcal{H}_N}\oplus0_{d_0}\right]\hat{P}_i\right\}\, ,
\end{align}
where the last equality comes from the fact that $\hat{P}_i=0_{\mathcal{H}_1}\oplus\ldots\oplus\hat{1}_{\mathcal{H}_i}\oplus\ldots\oplus0_{\mathcal{H}_N}\oplus0_{d_0}$. Then, by cyclicity of the trace, one gets
\begin{align}
&\mathrm{Tr}_{\mathcal{H}}\left\{\hat{\rho} \left[\bigoplus_{i=1}^N\left(\hat{A}_{\mathcal{A}_i}\otimes \hat{1}_{\mathcal{E}_i}\right)\oplus0_{d_0 }\right]\right\}=\sum_{i=1}^N \mathrm{Tr}_{\mathcal{H}}\left\{\hat{P}_i\hat{\rho} \hat{P}_i\left[0_{\mathcal{H}_1}\oplus\ldots\oplus(\hat{A}_{\mathcal{A}_i}\otimes\hat{1}_{\mathcal{E}_i})\oplus\ldots\oplus0_{\mathcal{H}_N}\oplus0_{d_0}\right]\right\} .
\end{align}
Each $\hat{P}_i\hat{\rho} \hat{P}_i$ can be seen as an operator lying in $\mathcal{B}(\mathcal{H}_i)$ upon restricting its domain and codomain. Therefore, one obtains
\begin{align}
&\mathrm{Tr}_{\mathcal{H}}\left\{\hat{\rho} \left[\bigoplus_{i=1}^N\left(\hat{A}_{\mathcal{A}_i}\otimes \hat{1}_{\mathcal{E}_i}\right)\oplus0_{d_0 }\right]\right\}=\sum_{i=1}^N \mathrm{Tr}_{\mathcal{H}_{i}}\left[\hat{P}_i\hat{\rho} \hat{P}_i(\hat{A}_{\mathcal{A}_i}\otimes\hat{1}_{\mathcal{E}_i})\right] .
\end{align}
Then, we have 
\begin{equation}
    \mathrm{Tr}_{\mathcal{H}_{i}}\left[\hat{P}_i\hat{\rho} \hat{P}_i(\hat{A}_{\mathcal{A}_i}\otimes\hat{1}_{\mathcal{E}_i})\right]=\mathrm{Tr}_{\mathcal{H}_{\mathcal{A}_i}} \left[\mathrm{Tr}_{\mathcal{H}_{\mathcal{E}_i}}(\hat{P}_i\hat{\rho} \hat{P}_i)\hat{A}_{\mathcal{A}_i}\right]\, ,
\end{equation}
as in the partial-trace program applied to $\mathcal{H}_i\simeq\mathcal{H}_{\mathcal{A}_i} \otimes\mathcal{H}_{\mathcal{E}_i}$: the partial trace $\mathrm{Tr}_{\mathcal{H}_{\mathcal{E}_i}}(\hat{P}_i\hat{\rho} \hat{P}_i)$ of the (unnormalised) state $\hat{P}_i\hat{\rho} \hat{P}_i\in\mathcal{B}(\mathcal{H}_i)$ reproduces the expectation values of the operators of the form $\hat{A}_{\mathcal{A}_i}\otimes\hat{1}_{\mathcal{E}_i}$.

We then get
\begin{align}
&\sum_{i=1}^N\mathrm{Tr}_{\mathcal{H}_{\mathcal{A}_i}} \left[\mathrm{Tr}_{\mathcal{H}_{\mathcal{E}_i}}(\hat{P}_i\hat{\rho} \hat{P}_i)\hat{A}_{\mathcal{A}_i}\right]=\mathrm{Tr}_{\mathcal{H}}( \hat{1}_{\mathcal{A}} \hat{\rho})\times \mathrm{Tr}_{\mathcal{H}_{\mathcal{A}}}  \left\{\frac{1}{\mathrm{Tr}_{\mathcal{H}}( \hat{1}_{\mathcal{A}} \hat{\rho})}\left[\bigoplus_{i=1}^N\mathrm{Tr}_{\mathcal{H}_{\mathcal{E}_i}}(\hat{P}_i\hat{\rho} \hat{P}_i)\right]\left(\bigoplus_{i=1}^N \hat{A}_{\mathcal{A}_i}\right)\right\}\, ,
\end{align}
where $\frac{1}{\mathrm{Tr}_{\mathcal{H}}( \hat{1}_{\mathcal{A}} \hat{\rho})}\left[\oplus_{i=1}^N\mathrm{Tr}_{\mathcal{H}_{\mathcal{E}_i}}(\hat{P}_i\hat{\rho} \hat{P}_i)\right]$ belongs to $\oplus_{i=1}^N\mathcal{B}(\mathcal{H}_{\mathcal{A}_i})$. This proves existence and, at the same time, gives the explicit expression of $\hat{\rho}_{\mathcal{A}}$, which coincides with \cref{rhoA formule}.

\section{Independence of the velocity operator from boundary terms}
\label{app xdot no dep on bound}

Consider a bulk Lagrangian supplemented by the total time derivative of a function of $x$, $y$ and $t$
\begin{align}
\mathcal{L}&=\mathcal{L}_{\mathrm{bulk}}+\alpha\frac{\dd}{\dd t}F(x,y,t)\\ &=\mathcal{L}_{\mathrm{bulk}}+\alpha\dot{x}\frac{\partial F}{\partial x}+\alpha\dot{y}\frac{\partial F}{\partial y}+\alpha\frac{\partial F}{\partial t}\, .
\end{align}
Above $\alpha$ is assumed constant and introduced to keep track of the boundary term. All the time dependence is included in the function $F$. Here, we assume $F$ depends only on the configuration variables. Otherwise, any dependence on the velocities would give rise to second-order time derivatives which should necessarily cancel out in a Lagrangian yielding second-order equations of motion.
The conjugate momenta read
\begin{align}
\label{px}
    p_x&=\frac{\partial \mathcal{L}}{\partial \dot{x}}=\frac{\partial \mathcal{L}_{\mathrm{bulk}}}{\partial \dot{x}}+\alpha \frac{\partial F}{\partial x}\, ,\\ \label{py}
     p_y&=\frac{\partial \mathcal{L}}{\partial \dot{y}}=\frac{\partial \mathcal{L}_{\mathrm{bulk}}}{\partial \dot{y}}+\alpha \frac{\partial F}{\partial y}\, .
\end{align}
Thus, the system can be rewritten as
\begin{align}
\label{px:2}
    p_x-\alpha \frac{\partial F}{\partial x}&=\frac{\partial \mathcal{L}_{\mathrm{bulk}}}{\partial \dot{x}}(x,\dot{x},y,\dot{y})\, ,\\ \label{py:2}
     p_y-\alpha \frac{\partial F}{\partial y}&=\frac{\partial \mathcal{L}_{\mathrm{bulk}}}{\partial \dot{y}}(x,\dot{x},y,\dot{y})\, .
\end{align}
Inverting this system, $p_x$ and $p_y$ can only enter $\dot{x}$ through the combinations $p_x-\alpha\,\partial_x F$ and $p_y-\alpha\,\partial_y F$. Hence $\dot{x}=f(x,p_x-\alpha\,\partial_x F,y,p_y-\alpha\,\partial_y F)$, with $f$ independent of $\alpha$. In terms of the canonical momenta
\begin{align}
\label{ptilde}
    \tilde{p}_x&=p_x-\alpha\frac{\partial F}{\partial x}=\frac{\partial \mathcal{L}_{\mathrm{bulk}}}{\partial \dot{x}}\, ,\\ \tilde{p}_y&=p_y-\alpha\frac{\partial F}{\partial y}=\frac{\partial \mathcal{L}_{\mathrm{bulk}}}{\partial \dot{y}}\, ,
\end{align}
this reads
\begin{equation}
\dot{x}=f(x,\tilde{p}_x,y,\tilde{p}_y)\, .
\end{equation} For these canonical variables, the Hamiltonian reads
\begin{align}
    \tilde{H}(x,\tilde{p}_x,y,\tilde{p}_y)&=\dot{x}\tilde{p}_x+\dot{y}\tilde{p}_y-\mathcal{L}_{\mathrm{bulk}}(x,\dot{x},y,\dot{y})\, ,
\end{align}
for which there is no longer any $\alpha$ dependence. This proves that after quantisation, the operator $\hat{\dot{x}}$ does not depend on $\alpha$. 
This can also be seen from the equivalent definition
\begin{equation}
\hat{\dot{x}}=i[\hat{H},\hat{x}]=i[\hat{\tilde{H}},\hat{x}]\, ,
\end{equation}
where the second equality holds since $\hat{H}$ and $\hat{\tilde{H}}$ differ only by $\alpha\,\partial_t F(\hat{x},\hat{y},t)$, which commutes with $\hat{x}$. The commutator $i[\hat{\tilde{H}},\hat{x}]$ involves only $(\hat{x},\hat{\tilde{p}}_x,\hat{y},\hat{\tilde{p}}_y)$ and has neither explicit nor implicit dependence on $\alpha$, as these operators evolve according to $\hat{\tilde{H}}$, which is independent of $\alpha$.

\section{Partial-trace purity for interacting oscillators}

Consider a generic Hamiltonian of the form
\begin{equation}
  \hat{H} = \hat{H}_0 + \hat{H}_{\mathrm{int}} .
\end{equation}
In the interaction picture,
\begin{equation}
  \frac{\dd}{\dd t}\hat{\rho} = -i\left[\hat{H}_{\mathrm{int}}(t), \hat{\rho}\right] \, .
\end{equation}
Solved iteratively, this gives a power series in $\hat{H}_{\mathrm{int}}$,
\begin{equation}
\begin{split}
  \hat{\rho}(t) = \ \hat{\rho}_{\mathrm{vac}}
  - i \int_{t_0}^{t} \dd t' \left[\hat{H}_{\mathrm{int}}(t'), \hat{\rho}_{\mathrm{vac}}\right]
  - \int_{t_0}^{t} \dd t' \int_{t_0}^{t'} \dd t''
    \left[\hat{H}_{\mathrm{int}}(t'), \left[\hat{H}_{\mathrm{int}}(t''), \hat{\rho}_{\mathrm{vac}}\right]\right]
+ \mathcal{O}(\hat{H}_{\mathrm{int}}^3)\, ,
\end{split}
\end{equation}
where $\hat{\rho}_{\mathrm{vac}}$ is the initial vacuum state at $t_0$.
This state can be factorised as $\hat{\rho}_{\mathrm{vac}} = \hat{\rho}_{\mathrm{vac},x}\otimes\hat{\rho}_{\mathrm{vac},y}$ with $\hat{\rho}_{\mathrm{vac},x}=\ket{0_x}\bra{0_x}$ and similarly for $y$. Let $\hat{\rho}_x = \Try(\hat{\rho})$, and decompose
\begin{equation}
\hat{H}_{\mathrm{int}} = \sum_i \hat{A}_i \otimes \hat{B}_i\, ,
\end{equation}
where the $\hat{A}_i$ (resp. $\hat{B}_i$) are Hermitian operators acting on the $x$ (resp. $y$) sector. One then obtains
\begin{align}
  \hat{\rho}_x =\ & \hat{\rho}_{\mathrm{vac},x}
  - i \int_{t_0}^{t} \dd t' \sum_i K_i(t') \left[\hat{A}_i(t'), \hat{\rho}_{\mathrm{vac},x}\right] \notag\\
  & - \int_{t_0}^{t} \dd t' \int_{t_0}^{t'} \dd t'' \sum_{ij}
    \left\{ K_{ij}(t',t'')\left[\hat{A}_i(t'), \hat{A}_j(t'') \hat{\rho}_{\mathrm{vac},x}\right]
    - K_{ij}^*(t',t'')\left[\hat{A}_i(t'), \hat{\rho}_{\mathrm{vac},x} \hat{A}_j(t'')\right] \right\}\, ,
\end{align}
where we have used the cyclicity of the trace and introduced
\begin{align}
  K_i(t)& = \Try\left[\hat{B}_i(t) \hat{\rho}_{\mathrm{vac},y}\right]\, , \\
  K_{ij}(t,t') &= \Try\left[\hat{B}_i(t) \hat{B}_j(t')\hat{\rho}_{\mathrm{vac},y}\right] \, .
\end{align}
By squaring the above expression and evaluating its trace, we find
\begin{align}
  \gammax &= \Trx\left(\hat{\rho}_x^2\right)
  \\
  &= 1 - 2 \int_{t_0}^{t} \dd t' \int_{t_0}^{t} \dd t''\sum_{ij}
    \left[K_{ij}(t',t'') - K_i(t') K_j(t'')\right]
    \left[L_{ij}(t',t'') - L_i(t')L_j(t'')\right]\, ,
    \label{gammaxPT exp}
\end{align}
where we have used that, since $\hat{\rho}_{\mathrm{vac},x}$ is a pure state,
$\Trx\left(\hat{A}_i \hat{\rho}_{\mathrm{vac},x} \hat{A}_j \hat{\rho}_{\mathrm{vac},x}\right)
= \Trx\left(\hat{A}_i \hat{\rho}_{\mathrm{vac},x}\right) \Trx\left(\hat{A}_j \hat{\rho}_{\mathrm{vac},x}\right)$,
and we have introduced
\begin{align}
  L_i(t) &= \Trx\left[\hat{A}_i(t)\hat{\rho}_{\mathrm{vac},x}\right]\, , \\
  L_{ij}(t,t') &= \Trx\left[\hat{A}_i(t) \hat{A}_j(t')\hat{\rho}_{\mathrm{vac},x}\right] \, .
\end{align}
Note that, if $\hat{H}_0$ does not couple the two sectors, then $\hat{\rho}_x$ has the same
purity in the Schr\"odinger and interaction pictures, since they are related by a local unitary. This is why we work in the interaction picture.

Let us now apply these generic formulas to the problem at hand. For both toy models, $\hat{H}_0=\frac{1}{2}(\hat{x}^2 + \hat{p}_x^2+\hat{y}^2 + \hat{p}_y^2)$.
In the interaction picture, the operators are evolved with the free theory $\hat{H}_0$ and Heisenberg's equations read
$\dot{\hat{x}}=\hat{p}_x$, $\dot{\hat{p}}_x=-\hat{x}$, $\dot{\hat{y}}=\hat{p}_y$, and $\dot{\hat{p}}_y=-\hat{y}$.  They have the following solutions
\begin{equation}
  \begin{aligned}
    \hat{x}(t) &= \cos(t-t_0) \hat{x}(t_0) + \sin(t-t_0) \hat{p}_x(t_0), \\
    \hat{p}_x(t) &= \cos(t-t_0) \hat{p}_x(t_0) - \sin(t-t_0) \hat{x}(t_0), \\
    \hat{y}(t) &= \cos(t-t_0) \hat{y}(t_0) + \sin(t-t_0) \hat{p}_y(t_0), \\
    \hat{p}_y(t) &= \cos(t-t_0) \hat{p}_y(t_0) - \sin(t-t_0) \hat{y}(t_0) .
  \end{aligned}
\end{equation}

\subsection{Linear interaction $\lambda\dot x y$}
\label{apptoymodel2}

\subsubsection{Partial trace in the canonical variables $(x,p_x,y,p_y)$}
\label{apptoymodel2can1}
 Here, the interaction Hamiltonian is given by
\begin{equation}
  \hat{H}_{\mathrm{int}} = -\alpha\left(\hat{x}\hat{p}_y + \hat{y} \hat{p}_x\right) - \dot{\alpha} \hat{x} \hat{y}
  - \lambda \hat{y} \hat{p}_x + \mathcal{O}\left(\lambda^2,\alpha^2,\alpha\lambda\right)\, .
\end{equation}
Since deviations of the partial-trace purity from unity start at second order in $\hat{H}_{\mathrm{int}}$, see \cref{gammaxPT exp}, the interaction Hamiltonian is only needed at first order in $\lambda$ and $\alpha$.
This leads to
\begin{equation}
  \begin{aligned}
    \hat{A}_1 &= \hat{x}\, , & \hat{B}_1 &= -\alpha \hat{p}_y\, , \\
    \hat{A}_2 &= \hat{p}_x\, , & \hat{B}_2 &= -\alpha \hat{y}\, , \\
    \hat{A}_3 &= \hat{x}\, , & \hat{B}_3 &= -\dot{\alpha} \hat{y}\, , \\
    \hat{A}_4 &= \hat{p}_x\, , & \hat{B}_4 &= -\lambda \hat{y}\  .
  \end{aligned}
\end{equation}
Since the initial state is the Gaussian vacuum, we obtain
\begin{equation}
  L_i(t) =
  \begin{pmatrix} 0 \\ 0 \\ 0 \\ 0 \end{pmatrix}\, ,
  \qquad
  K_i(t) =
  \begin{pmatrix} 0 \\ 0 \\ 0 \\ 0 \end{pmatrix}\, ,
\end{equation}
and
\begin{equation}
  L_{ij}(t,t') = \frac{e^{i(t'-t)}}{2}
  \begin{pmatrix}
    1 & i & 1 & i \\
    -i & 1 & -i & 1 \\
    1 & i & 1 & i \\
    -i & 1 & -i & 1
  \end{pmatrix}\, ,
\end{equation}
\begin{equation}
\begin{split}
 & K_{ij}(t,t')=\  \frac{e^{i(t'-t)}}{2}
  \begin{pmatrix}
    \alpha(t)\alpha(t') & -i\alpha(t)\alpha(t') & -i\alpha(t)\dot{\alpha}(t') & -i\alpha(t)\lambda(t') \\
    i\alpha(t)\alpha(t') & \alpha(t)\alpha(t') & \alpha(t)\dot{\alpha}(t') & \alpha(t)\lambda(t') \\
    i\dot{\alpha}(t)\alpha(t') & \dot{\alpha}(t)\alpha(t') & \dot{\alpha}(t)\dot{\alpha}(t') & \dot{\alpha}(t)\lambda(t') \\
    i\lambda(t)\alpha(t') & \lambda(t)\alpha(t') & \lambda(t)\dot{\alpha}(t') & \lambda(t)\lambda(t')
  \end{pmatrix} \, .
\end{split}
\end{equation}

From these expressions, one finds
\begin{equation}
\begin{split}
  \sum_{ij} \left[K_{ij}(t,t') - K_i(t)K_j(t')\right]\left[L_{ij}(t,t') - L_i(t)L_j(t')\right]=& \ \frac{e^{2i(t'-t)}}{4}\Big\{
4\alpha(t)\alpha(t')
- 2i\alpha(t)\dot\alpha(t')
+ 2\alpha(t)\lambda(t')\\
&
+ 2i\dot\alpha(t)\alpha(t')
+ \dot\alpha(t)\dot\alpha(t')
+ i\dot\alpha(t)\lambda(t')
+ 2\lambda(t)\alpha(t')\\
&
- i\lambda(t)\dot\alpha(t')
+ \lambda(t)\lambda(t')
\Big\}\, .
\end{split}
 \end{equation}

This can be rewritten in terms of total derivatives as
\begin{align}
\sum_{ij}\left[K_{ij}(t,t') - K_i(t)K_j(t')\right]\left[L_{ij}(t,t') - L_i(t)L_j(t')\right]=& \frac{1}{4}\Bigg\{
\frac{\dd}{\dd t}\frac{\dd}{\dd t'}\left[e^{2i(t'-t)}\alpha(t)\alpha(t')\right]
+ i\frac{\dd}{\dd t}\left[e^{2i(t'-t)}\alpha(t)\lambda(t')\right] \notag\\
&
- i\frac{\dd}{\dd t'}\left[e^{2i(t'-t)}\lambda(t)\alpha(t')\right]
+ e^{2i(t'-t)}\lambda(t)\lambda(t')
\Bigg\}\, .
\end{align}
Inserting this into \cref{gammaxPT exp} and using $\alpha(t_0)=0$, one finds
\begin{equation}
\begin{split}
    \gammax(t)= 1&-\frac{1}{2}\int_{t_0}^t\dd t'\int_{t_0}^t\dd t''\lambda(t')\lambda(t'')\cos[2(t'-t'')]-\frac{\alpha(t)^2}{2}-\alpha(t)\int_{t_0}^{t} \dd t'\lambda(t')\sin[2(t-t')]\, .
\end{split}
\end{equation}

\subsubsection{Partial trace in the canonical variables $(x,\tilde{p}_x,y,\tilde{p}_y)$}
\label{apptoymodel2can2}

Applying the same procedure in canonical variables $(x,\tilde{p}_x,y,\tilde{p}_y)$ for which
\begin{equation}
    \hat{H}_{\mathrm{int}}=\lambda \hat{x}\hat{\tilde{p}}_y +\dot{\lambda}\hat{x}\hat{y}+\mathcal{O}(\lambda^2)\, ,
\end{equation}
one gets
\begin{equation}
  \begin{aligned}
    \hat{A}_1 &= \hat{x}\, , & \hat{B}_1 &= \lambda\hat{\tilde{p}}_y\, , \\
    \hat{A}_2 &= \hat{x}\, , & \hat{B}_2&=\dot{\lambda}\hat{y} .
  \end{aligned}
\end{equation}
Since $\lambda(t_0)=\alpha(t_0)=0$, $\tilde{p}_x$ and $\tilde{p}_y$ coincide with $p_x$ and $p_y$ at $t_0$, so that the initial state is also the Gaussian vacuum for $(x,\tilde{p}_x,y,\tilde{p}_y)$.
Therefore, this leads to
\begin{equation}
  L_i(t) =
  \begin{pmatrix} 0 \\ 0 \end{pmatrix}\, ,
  \qquad
  K_i(t) =
  \begin{pmatrix} 0 \\ 0 \end{pmatrix}\, ,
\end{equation}
and
\begin{equation}
  L_{ij}(t,t') = \frac{e^{i(t'-t)}}{2}
  \begin{pmatrix}
    1 & 1 \\
    1 & 1  
  \end{pmatrix}\, ,\quad 
 K_{ij}(t,t')=\  \frac{e^{i(t'-t)}}{2}
  \begin{pmatrix}
   \lambda(t)\lambda(t') & -i\lambda(t)\dot{\lambda}(t') \\
    i\dot{\lambda}(t)\lambda(t') & \dot{\lambda}(t)\dot{\lambda}(t')
  \end{pmatrix} \, .
\end{equation}
From these expressions, one finds
\begin{equation}
\begin{split}
  \sum_{ij} \left[K_{ij}(t,t') - K_i(t)K_j(t')\right]\left[L_{ij}(t,t') - L_i(t)L_j(t')\right]=& \ \frac{e^{2i(t'-t)}}{4}\left\{\lambda(t)\lambda(t')-i\lambda(t)\dot{\lambda}(t')+i\dot{\lambda}(t)\lambda(t')+\dot{\lambda}(t)\dot{\lambda}(t')\right\}\, .
\end{split}
 \end{equation}

This can be rewritten in terms of total derivatives as
\begin{equation}
\begin{split}
  \sum_{ij} \left[K_{ij}(t,t') - K_i(t)K_j(t')\right]\left[L_{ij}(t,t') - L_i(t)L_j(t')\right]=& \frac{1}{4}\Bigg\{
  \frac{\dd}{\dd t}\frac{\dd}{\dd t'}\left[e^{2i(t'-t)}\lambda(t)\lambda(t')\right]
  - i\frac{\dd}{\dd t}\left[e^{2i(t'-t)}\lambda(t)\lambda(t')\right] \\
  &+ i\frac{\dd}{\dd t'}\left[e^{2i(t'-t)}\lambda(t)\lambda(t')\right]
  + e^{2i(t'-t)}\lambda(t)\lambda(t')
  \Bigg\}\, .
\end{split}
\end{equation}
Making use of \cref{gammaxPT exp}, we get \cref{puritytmbisalgebra}.

\subsection{Non-linear interaction $\mu\dot x^2 y$}
\label{apptoymodel3}
 
Here, the interaction Hamiltonian is given by
\begin{equation}
  \hat{H}_{\mathrm{int}} = -\alpha\left(\hat{x} \hat{p}_y + \hat{y} \hat{p}_x\right) - \dot{\alpha} \hat{x} \hat{y}
  - \mu \hat{y} \hat{p}_x^2 + \mathcal{O}\left(\mu^2,\alpha^2,\alpha\mu\right)\, ,
\end{equation}
which leads to
\begin{equation}
  \begin{aligned}
    \hat{A}_1 &= \hat{x}\, , & \hat{B}_1 &= -\alpha \hat{p}_y\, , \\
    \hat{A}_2 &= \hat{p}_x\, , & \hat{B}_2 &= -\alpha \hat{y}\, , \\
    \hat{A}_3 &= \hat{x}\, , & \hat{B}_3 &= -\dot{\alpha} \hat{y}\, , \\
    \hat{A}_4 &= \hat{p}_x^2\, , & \hat{B}_4 &= -\mu \hat{y} \, .
  \end{aligned}
\end{equation}

Since the initial state is the Gaussian vacuum, we obtain
\begin{equation}
  L_i(t) =
  \begin{pmatrix} 0 \\ 0 \\ 0 \\ 1/2 \end{pmatrix}\, ,
  \qquad
  K_i(t) =
  \begin{pmatrix} 0 \\ 0 \\ 0 \\ 0 \end{pmatrix}\, ,
\end{equation}
and
\begin{equation}
  L_{ij}(t,t') = \frac{e^{i(t'-t)}}{2}
  \begin{pmatrix}
    1 & i & 1 & 0 \\
    -i & 1 & -i & 0 \\
    1 & i & 1 & 0 \\
    0 & 0 & 0 & e^{i(t'-t)}+\frac{e^{-i(t'-t)}}{2}
  \end{pmatrix}\, ,
\end{equation}
\begin{equation}
\begin{split}
 & K_{ij}(t,t')= \ \frac{e^{i(t'-t)}}{2} \begin{pmatrix}
    \alpha(t)\alpha(t') & -i\alpha(t)\alpha(t') & -i\alpha(t)\dot{\alpha}(t') & -i\alpha(t)\mu(t') \\
    i\alpha(t)\alpha(t') & \alpha(t)\alpha(t') & \alpha(t)\dot{\alpha}(t') & \alpha(t)\mu(t') \\
    i\dot{\alpha}(t)\alpha(t') & \dot{\alpha}(t)\alpha(t') & \dot{\alpha}(t)\dot{\alpha}(t') & \dot{\alpha}(t)\mu(t') \\
    i\mu(t)\alpha(t') & \mu(t)\alpha(t') & \mu(t)\dot{\alpha}(t') & \mu(t)\mu(t')
  \end{pmatrix} \, .
\end{split}
\end{equation}

From these expressions, one finds
\begin{equation}
\begin{split}
  \sum_{ij} \left[K_{ij}(t,t') - K_i(t)K_j(t')\right]\left[L_{ij}(t,t') - L_i(t)L_j(t')\right]=&\ \frac{1}{4}\mu(t)\mu(t')e^{3i(t'-t)}
  + \frac{i}{2}\dot{\alpha}(t)\alpha(t') e^{2i(t'-t)} \\
  & + \frac{1}{4}\dot{\alpha}(t)\dot{\alpha}(t') e^{2i(t'-t)}
  + \alpha(t)\alpha(t') e^{2i(t'-t)}\\ &
  - \frac{i}{2}\alpha(t)\dot{\alpha}(t') e^{2i(t'-t)} \, .
\end{split}
\end{equation}
The last four terms on the right-hand side form a total derivative with respect to $t$ and $t'$, namely
\begin{equation}
\begin{split}
  &\sum_{ij} \left[K_{ij}(t,t') - K_i(t)K_j(t')\right]\left[L_{ij}(t,t') - L_i(t)L_j(t')\right]= \frac{1}{4}\mu(t)\mu(t') e^{3i(t'-t)}
  + \frac{1}{4}\frac{\dd}{\dd t}\frac{\dd}{\dd t'}\left[\alpha(t)\alpha(t') e^{2i(t'-t)}\right]\, ,
\end{split}
\end{equation}
which follows from the fact that the $\alpha$ terms come from a total derivative
in the action we started from. Inserting this into \cref{gammaxPT exp} and using $\alpha(t_0)=0$, one finds
\begin{equation}
  \gammax = 1 - \frac{1}{2} \int_{t_0}^{t} \dd t'
  \int_{t_0}^{t} \dd t'' \mu(t')\mu(t'') \cos[3(t''-t')]
  - \frac{\alpha(t)^2}{2}\, .
\end{equation}

\section{Probability distribution of the centre label}
\label{app:TM3:p(y)}

The distribution $p(y)$ is the Fourier transform of the characteristic function $\bra{\Omega} e^{i\xi\hat{y}(t)}\ket{\Omega}$, which we compute at second order in $\mu$ with the in-in formalism, using the Hamiltonian written in the variables $(x,\tilde{p}_x,y,\tilde{p}_y)$,
\begin{equation}
     \hat{H}=\frac{1}{2}(\hat{x}^2+\hat{\tilde{p}}_x^2+\hat{y}^2+\hat{\tilde{p}}_y^2)-\mu \hat{y}\hat{\tilde{p}}_x^2+2\mu^2\hat{y}^2\hat{\tilde{p}}_x^2\ .
\end{equation}
Since $\alpha(t_0)=0$, $\tilde{p}_x$ and $\tilde{p}_y$ coincide with $p_x$ and $p_y$ at $t_0$, so that the initial state is also the Gaussian vacuum for $(x,\tilde{p}_x,y,\tilde{p}_y)$. We write it $\ket{\Omega}=\ket{0_x}\ket{0_y}\equiv\ket{0}$, and the in-in formula reads
\begin{align}
    \bra{\Omega} e^{i\xi\hat{y}(t)}\ket{\Omega}&=\bra{0}\overline{T}e^{i\int_{t_0}^t \dd t' \hat{H}_{\mathrm{int}}(t')}\ e^{i\xi\hat{y}(t)}\ Te^{-i\int_{t_0}^t \dd t'' \hat{H}_{\mathrm{int}}(t'')}\ket{0}\\
    &= \bra{\Omega} e^{i\xi\hat{y}(t)}\ket{\Omega}^{(0)}+ \bra{\Omega} e^{i\xi\hat{y}(t)}\ket{\Omega}^{(1)}+ \bra{\Omega} e^{i\xi\hat{y}(t)}\ket{\Omega}^{(2)}+\ldots\ ,
\end{align}
where operators on the right-hand side are in the interaction picture, with 
\begin{align}
         \bra{\Omega} e^{i\xi\hat{y}(t)}\ket{\Omega}^{(0)}=&\  \bra{0} e^{i\xi\hat{y}(t)}\ket{0}\ , \\
          \displaystyle \bra{\Omega} e^{i\xi\hat{y}(t)}\ket{\Omega}^{(1)}=&\ i\int^t_{t_0} \dd t_1 \bra{0}[-\mu(t_1) \hat{y}(t_1)\hat{\tilde{p}}_x^2(t_1),e^{i\xi\hat{y}(t)}]\ket{0}\ ,\\
\bra{\Omega} e^{i\xi\hat{y}(t)}\ket{\Omega}^{(2)}\notag =&-\int_{t_0}^t\dd t_1\int_{t_0}^{t_1}\dd t_2\bra{0}[-\mu(t_2) \hat{y}(t_2)\hat{\tilde{p}}_x^2(t_2),[-\mu(t_1) \hat{y}(t_1)\hat{\tilde{p}}_x^2(t_1),e^{i\xi\hat{y}(t)}]]\ket{0}\notag \\
& +i\int^t_{t_0} \dd t_1 \bra{0}[2\mu^2(t_1)\hat{y}^2(t_1)\hat{\tilde{p}}_x^2(t_1),e^{i\xi\hat{y}(t)}]\ket{0}\ .
\end{align}

\textit{Zeroth order.} One has
\begin{equation}
      \bra{\Omega} e^{i\xi\hat{y}(t)}\ket{\Omega}^{(0)}=e^{-\frac{\xi^2}{4}}\ .
\end{equation}

\textit{First order.} We have
\begin{align}
      \bra{\Omega} e^{i\xi\hat{y}(t)}\ket{\Omega}^{(1)} =&-i\int_{t_0}^t\dd t_1\mu(t_1)\bra{0}[\hat{\tilde{p}}_x^2(t_1)\hat{y}(t_1),e^{i\xi\hat{y}(t)}]\ket{0}\\
      =&-i\int_{t_0}^t\dd t_1\mu(t_1)\bra{0_x}\hat{\tilde{p}}_x^2(t_1)\ket{0_x}\bra{0_y}[\hat{y}(t_1),e^{i\xi\hat{y}(t)}]\ket{0_y}\\
      =&-\frac{i}{2}\int_{t_0}^t\dd t_1\mu(t_1)\bra{0_y}[\hat{y}(t_1),e^{i\xi\hat{y}(t)}]\ket{0_y}\, .
\end{align}

Writing
\begin{equation}
    \hat{y}(t_1)=\cos(t_1-t)\hat{y}(t)+\sin(t_1-t)\hat{\tilde{p}}_y(t)\ ,
\end{equation}
one obtains
\begin{align}
\label{commutator}
    [\hat{y}(t_1),e^{i\xi\hat{y}(t)}]&=\sin(t_1-t)[\hat{\tilde{p}}_y(t),e^{i\xi\hat{y}(t)}]\\
    &=\sin(t_1-t)\xi e^{i\xi\hat{y}(t)}\ .
\end{align}
We thus obtain
\begin{align}
     \bra{\Omega} e^{i\xi\hat{y}(t)}\ket{\Omega}^{(1)}=-\frac{i}{2}\xi e^{-\frac{\xi^2}{4}}I_1(t)\, ,
\end{align}
where $I_1$ is defined in \cref{eq:I1:TM3}.
\vskip10pt
\textit{Second order.} We write
\begin{equation}
    \bra{\Omega} e^{i\xi\hat{y}(t)}\ket{\Omega}^{(2)}=A+B\, ,
\end{equation}
with 
\begin{align}
    A&=-\int_{t_0}^t\dd t_1\int_{t_0}^{t_1}\dd t_2\bra{0}[-\mu(t_2) \hat{y}(t_2)\hat{\tilde{p}}_x^2(t_2),[-\mu(t_1) \hat{y}(t_1)\hat{\tilde{p}}_x^2(t_1),e^{i\xi\hat{y}(t)}]]\ket{0}\, , \\
B&=i\int^t_{t_0} \dd t_1 \bra{0}[2\mu^2(t_1)\hat{y}^2(t_1)\hat{\tilde{p}}_x^2(t_1),e^{i\xi\hat{y}(t)}]\ket{0}\ .
\end{align}
Using \cref{commutator}, we get
\begin{align}
     A=&-\int_{t_0}^t\dd t_1\int_{t_0}^{t_1}\dd t_2\bra{0}\left[-\mu(t_2) \hat{y}(t_2)\hat{\tilde{p}}_x^2(t_2),-\mu(t_1)\hat{\tilde{p}}_x^2(t_1)\sin(t_1-t)\xi e^{i\xi\hat{y}(t)}\right]\ket{0}\\
=&-\xi\int_{t_0}^t\dd t_1\int_{t_0}^{t_1}\dd t_2\mu(t_1)\mu(t_2)\sin(t_1-t)\bra{0}\left[\hat{\tilde{p}}_x^2(t_2)\hat{y}(t_2),\hat{\tilde{p}}_x^2(t_1) e^{i\xi\hat{y}(t)}\right]\ket{0}\ .
\end{align}
The remaining expectation value factorises as 
\begin{align}
    \bra{0}\left[\hat{\tilde{p}}_x^2(t_2)\hat{y}(t_2),\hat{\tilde{p}}_x^2(t_1) e^{i\xi\hat{y}(t)}\right]\ket{0}= &\ \bra{0_x}\hat{\tilde{p}}^2_x(t_2)\hat{\tilde{p}}^2_x(t_1)\ket{0_x}\bra{0_y}\hat{y}(t_2)e^{i\xi\hat{y}(t)}\ket{0_y}\notag\\
    &-\bra{0_x}\hat{\tilde{p}}^2_x(t_1)\hat{\tilde{p}}^2_x(t_2)\ket{0_x}\bra{0_y}e^{i\xi\hat{y}(t)}\hat{y}(t_2)\ket{0_y}\ . 
\end{align}
Using 
\begin{align}
\bra{0_x}\hat{\tilde{p}}^2_x(t_2)\hat{\tilde{p}}^2_x(t_1)\ket{0_x}&=\frac{1}{4}+\frac{1}{2}e^{-2i(t_2-t_1)}\ ,\\
\bra{0_y}\hat{y}(t_2)e^{i\xi\hat{y}(t)}\ket{0_y}&=\frac{i}{2}\xi e^{-\frac{\xi^2}{4}}e^{i(t-t_2)}\, ,
\end{align}
we obtain
\begin{align}
    \bra{0}\left[\hat{\tilde{p}}_x^2(t_2)\hat{y}(t_2),\hat{\tilde{p}}_x^2(t_1) e^{i\xi\hat{y}(t)}\right]\ket{0}=\xi e^{-\frac{\xi^2}{4}}\left(-\frac{1}{4}\sin(t-t_2)-\frac{1}{2}\sin(2t_1+t-3t_2)\right)\ .
\end{align}
This leads to
\begin{align}
    A=&\frac{1}{4}\xi^2e^{-\frac{\xi^2}{4}}\int_{t_0}^t\dd t_1\int_{t_0}^{t_1}\dd t_2\mu(t_1)\mu(t_2)\sin(t_1-t)\left[\sin(t-t_2)+2\sin(2t_1+t-3t_2)\right]\, .
\end{align}
In addition,
\begin{align}
      B=&2i\int_{t_0}^t\dd t_1\mu^2(t_1)\bra{0}[\hat{\tilde{p}}_x^2(t_1)\hat{y}^2(t_1),e^{i\xi\hat{y}(t)}]\ket{0}\\
      =&2i\int_{t_0}^t\dd t_1\mu^2(t_1)\bra{0_x}\hat{\tilde{p}}_x^2(t_1)\ket{0_x}\bra{0_y}[\hat{y}^2(t_1),e^{i\xi\hat{y}(t)}]\ket{0_y}\\
      =&i\int_{t_0}^t\dd t_1\mu^2(t_1)\bra{0_y}[\hat{y}^2(t_1),e^{i\xi\hat{y}(t)}]\ket{0_y}\\
      =&\frac{1}{2}\xi^2e^{-\frac{\xi^2}{4}}\int_{t_0}^{t}\dd t_1\mu^2(t_1)\sin[2(t-t_1)]\ .
\end{align}
Summing both contributions, one obtains
\begin{equation}
    \bra{\Omega} e^{i\xi\hat{y}(t)}\ket{\Omega}^{(2)}=\frac{1}{4}\xi^2e^{-\frac{\xi^2}{4}}I_2(t)\, ,
\end{equation}
where $I_2$ is defined in \cref{eq:I2:TM3}.
\vskip10pt

The distribution $p(y)$ then follows order by order from a Fourier transform,
\begin{equation}
    p(y)=p^{(0)}(y)+p^{(1)}(y)+p^{(2)}(y)+\ldots\, ,
\end{equation}
with $p^{(n)}(y)=\frac{1}{2\pi}\int_{-\infty}^{+\infty}\dd\xi\, e^{-i\xi y}\bra{\Omega} e^{i\xi\hat{y}(t)}\ket{\Omega}^{(n)}$. Inserting the above results, we get
\begin{equation}
    \begin{cases}
        p^{(0)}(y)=\frac{1}{\sqrt{\pi}}e^{-y^2}\ ,\\
        p^{(1)}(y)=-\frac{1}{\sqrt{\pi}}ye^{-y^2}I_1(t)\ ,\\
        p^{(2)}(y)=\frac{1}{2\sqrt{\pi}}(1-2y^2)e^{-y^2}I_2(t)\ .
    \end{cases}
    \label{AppD:p(y)}
\end{equation}
As expected, we have
\begin{align}
    \int\dd y\  p^{(0)}(y)=1\ ,\quad \int\dd y\  p^{(1)}(y)=\int\dd y \ p^{(2)}(y)=0\ .
\end{align}
The sum of these three contributions reproduces \cref{eq:p(y):TM3:pert}. Inserting it into \cref{eq:purity:norm:TM3,eq:entropy:shifted:TM3} finally gives \cref{eq:RA:SA:TM3}.

\end{widetext}

\bibliographystyle{JHEP}
\bibliography{biblio}

\end{document}